\documentclass[conference,compsoc]{IEEEtran}
\ifCLASSOPTIONcompsoc

  \usepackage[nocompress]{cite}
\else
  \usepackage{cite}
\fi

\usepackage{array,tabularx,makecell,hhline,caption}
\usepackage{booktabs,array,tabularx}
\usepackage{array}
\usepackage{booktabs}
\usepackage{multirow}
\usepackage{makecell}
\usepackage{amsmath}
\usepackage{svg}
\usepackage{graphicx}
\usepackage{enumitem}
\usepackage{array,tabularx,multirow,makecell,amsmath}
\usepackage{booktabs,multirow,tabularx}
\usepackage[table]{xcolor}
\usepackage{capt-of}
\usepackage{caption}
\usepackage{float}
\usepackage{booktabs,multirow,tabularx,threeparttable}
\usepackage{makecell}
\usepackage[table]{xcolor}
\usepackage{tabularray}
\usepackage{xcolor,colortbl}
\usepackage[caption=false,font=footnotesize]{subfig}

\ifCLASSINFOpdf
\else
\fi

\begin{document}

\title{Your Cache Leaves a Trail: Prompt Leakage through CPU–GPU KV-Cache Management}
\author{%
\IEEEauthorblockN{%
Chong Zhang\textsuperscript{1},
Peng Sun\textsuperscript{1,*},
Xiang Li\textsuperscript{2},
Juan Luo\textsuperscript{1},
Jiahui Hu\textsuperscript{3},\\
Xiaoyi Pang\textsuperscript{4},
Liantao Wu\textsuperscript{5},
Honglong Chen\textsuperscript{6},
and Zhibo Wang\textsuperscript{7}}
\IEEEauthorblockA{%
\textsuperscript{1}Hunan University \quad
\textsuperscript{2}The Chinese University of Hong Kong, Shenzhen \quad
\textsuperscript{3}Nanchang University\\
\textsuperscript{4}The Hong Kong University of Science and Technology \quad
\textsuperscript{5}East China Normal University\\
\textsuperscript{6}China University of Petroleum (East China) \quad
\textsuperscript{7}Zhejiang University}
\IEEEauthorblockA{%
\texttt{zc26@hnu.edu.cn, psun@hnu.edu.cn, 220019035@link.cuhk.edu.cn}\\
\texttt{juanluo@hnu.edu.cn, jiahuihu@ncu.edu.cn, xypang@ust.hk}\\
\texttt{ltwu@sei.ecnu.edu.cn, chenhl@upc.edu.cn, zhibowang@zju.edu.cn}\\
\textsuperscript{*}Corresponding author: Peng Sun.}
}

\maketitle

\captionsetup[figure]{
    labelfont=bf, 
    justification=raggedright, 
    singlelinecheck=false
}

\captionsetup[table]{
    labelfont=bf, 
    justification=centering
}
\begin{abstract}
    KV-cache offloading enables memory-efficient long-context large language model (LLM) inference by extending limited GPU memory with higher-capacity CPU memory. To reduce the resulting CPU-GPU transfer overhead, query-driven KV selection accesses only the cached states most relevant to each computation. However, the interaction of query-dependent KV demands with cache residency and replacement policies produces distinctive patterns of reuse, loading, and eviction. These input-dependent management footprints expose an overlooked privacy risk: the management of cached data can itself reveal sensitive information about user prompts.

    To investigate this risk, we present KvTrail, an attack framework that infers private prompt information from KV-cache management behavior without accessing prompt text or KV tensor contents. Rather than assuming access to complete internal management traces, KvTrail demonstrates how these footprints can be exploited through two independent observation paths: correlating management records exported to a compromised metadata consumer and extracting anonymous activity patterns through shared-GPU probing. Both paths support coarse-grained prompt attribute inference and fine-grained structured semantic recovery, yielding four attack variants that infer prompt domains, user intents, sensitive attributes, and keywords. We evaluate KvTrail on three representative KV-selection systems, each paired with a different LLM. Metadata- and hardware-based attacks achieve up to 96\% and 90\% prompt-domain inference accuracy, respectively, while also recovering finer-grained semantic information. Notably, CPU-GPU transfer-contention measurements alone achieve 85.2\% domain accuracy, demonstrating that offloading activity itself is an exploitable leakage signal. To our knowledge, KvTrail is the first systematic investigation of prompt leakage through query-driven CPU-GPU KV-cache management. Our findings reveal that the privacy boundary of LLM inference extends beyond cached data to the management decisions and data movements governing its use.
\end{abstract}

\IEEEpeerreviewmaketitle
\section{Introduction}

Large language models (LLMs) increasingly power applications such as long-document analysis, code assistance, and multi-turn conversations~\cite{Bai24ACL,Bai25ACL}. These applications often require processing lengthy inputs and growing interaction histories. To avoid recomputing the key and value states of previously processed tokens, inference systems maintain a key-value (KV) cache. While this reuse reduces computation, it also imposes a growing memory burden: as context lengths and request concurrency increase, KV caches consume substantial GPU memory and compete with model weights for limited capacity~\cite{Kwon2023SOSP,lee2024infinigen}. KV-cache offloading alleviates this bottleneck by storing part of the cache in higher-capacity CPU memory and transferring required KV states to the GPU on demand. Practical LLM inference systems such as FlexGen and vLLM already employ CPU-backed KV-cache offloading~\cite{Sheng23ICML,vLLM2026Offloading}.

\begin{figure}[t]
    \centering
    \includegraphics[width=\linewidth]{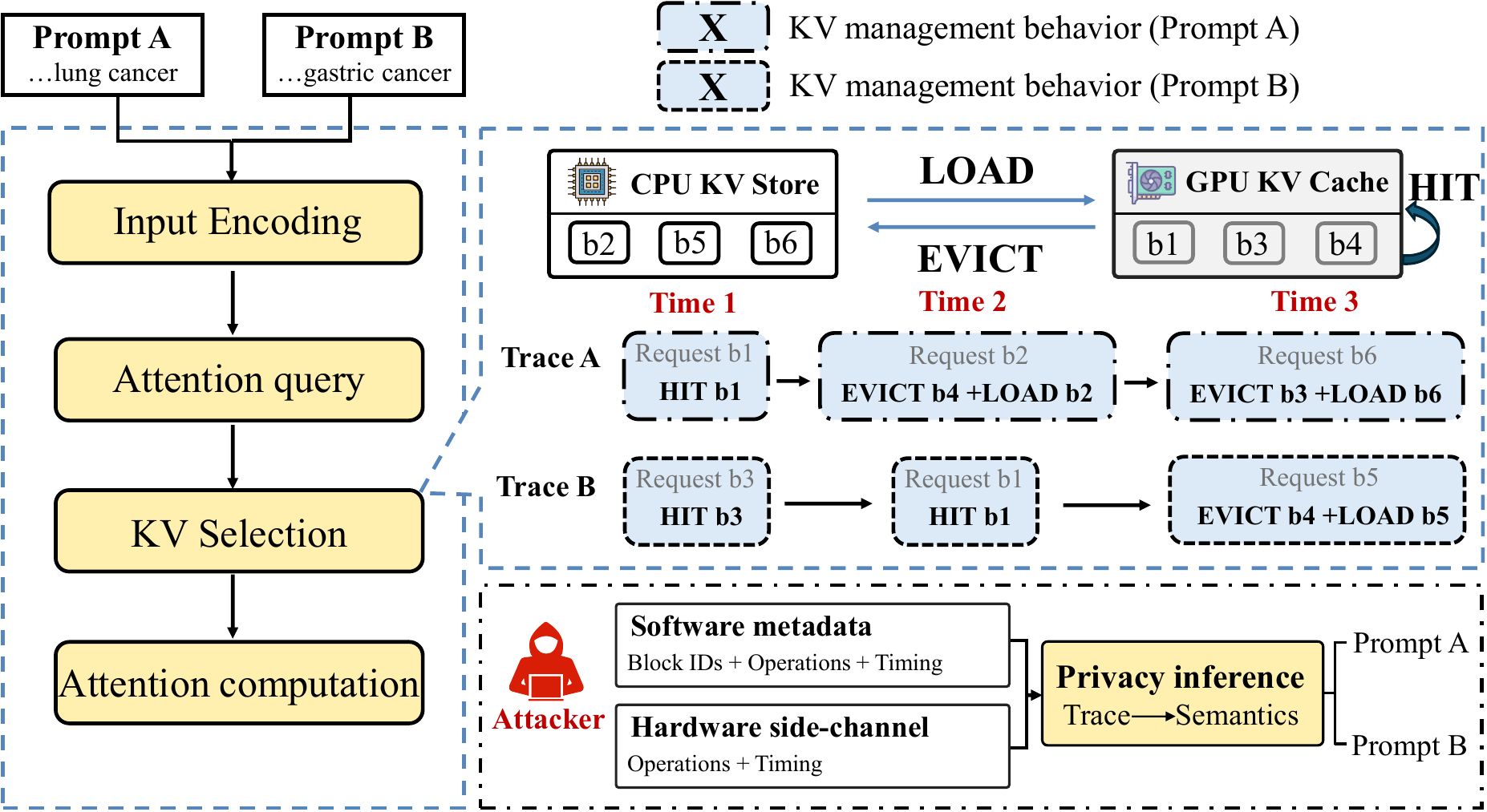}
    \caption{\textbf{Motivation of KvTrail.} Two private prompts induce different KV access demands, which interact with the same initial GPU cache state to produce distinct patterns of reuse, loading, and eviction. These management footprints may become visible through exported metadata or shared-GPU activity, allowing an adversary to infer sensitive prompt information without accessing the underlying KV contents.}
    \label{fig:KvTrail-Motivation}
\end{figure}

While KV-cache offloading alleviates GPU memory pressure, it introduces costly CPU-GPU transfers that can undermine inference efficiency. To reduce unnecessary KV transfers, recent systems exploit attention sparsity to selectively access the KV states most relevant to each computation. For instance, InfiniGen predicts important KV entries for selective prefetching~\cite{lee2024infinigen}, Quest employs query-aware KV page selection~\cite{Quest}, and RetrievalAttention uses query-guided vector retrieval with CPU-GPU co-execution~\cite{Retrieval}. More recently, HiSparse and SPIN have further integrated sparse KV selection with hierarchical memory management~\cite{Xie26HiSparse,Zhao26SPINHierarchical}. Across these approaches, attention queries guide KV selection, either directly or through prediction. Because these queries depend on the processed input, different user prompts can induce different KV access demands.

These input-dependent KV access demands also shape cache management in offloading systems. For KV states required on the GPU, the cache manager reuses resident states (HIT) or loads nonresident, CPU-backed states (LOAD). When GPU capacity is insufficient, it may evict resident states to free space (EVICT). The resulting management behavior depends not only on which KV states are requested, but also on their current GPU residency and the cache replacement policy. As illustrated in Figure~\ref{fig:KvTrail-Motivation}, different prompts can therefore produce distinct patterns of reuse, loading, and eviction, even under the same initial cache state. These input-dependent management footprints create a privacy risk: sensitive prompt information may be exposed without revealing the underlying KV contents.

Prior studies have demonstrated prompt leakage through KV-cache sharing, exposed KV tensor contents, and input-dependent model execution~\cite{Wu25NDSS,Luo26NDSS,Ding25CCS}. Most closely related, SparLeak~\cite{Chen26SparLeak} exploits GPU memory-access patterns induced by sparse attention to infer query attributes and recover generated tokens. However, the privacy implications of managing offloaded KV states across CPU and GPU memory remain largely unexplored. This raises a distinct question: \emph{To what extent can adversaries infer private prompt information from KV reuse, loading, and eviction without accessing prompt text or KV tensor contents?}

To answer this question, we present \textbf{KvTrail}, an attack framework that systematically examines prompt leakage through input-dependent KV-cache management. Although the cache manager internally tracks KV accesses, residency changes, and replacement operations, adversaries generally cannot observe its complete management history. Instead, they may obtain only partial management records exported through software interfaces or indirect activity signals from shared hardware resources. Hence, the key challenge is to determine whether these restricted observations preserve sufficient input-dependent information to infer private prompt semantics.

KvTrail addresses this challenge through two independent observation paths. The \textbf{software metadata path} correlates management records exported to a compromised metadata consumer, combining logs, telemetry, and shared-memory metadata to reconstruct block-associated management activity. The \textbf{hardware side-channel path} leverages CPU-GPU transfer contention and shared-GPU probing~\cite{tan2021invisible,jin2026NDSS} to extract anonymous activity patterns without accessing internal management records or identifying individual KV blocks. Based on these observations, KvTrail performs two privacy inference tasks: \textbf{prompt attribute inference}, which identifies coarse-grained prompt domains, and \textbf{prompt semantic recovery}, which further infers user intents, sensitive attributes, and keywords. Their combination yields four attack variants: Metadata Attribute Inference Attack (MAA), Side-channel Attribute Inference Attack (SAA), Metadata Semantic Recovery Attack (MSA), and Side-channel Semantic Recovery Attack (SSA).

Our main contributions are summarized as follows:

\begin{itemize}[leftmargin=*]

    \item \textbf{A New Attack Surface for Prompt Leakage.}
    To our knowledge, we are the first to systematically investigate prompt leakage via query-driven CPU-GPU KV cache management. We reveal how input-dependent KV access demands interact with cache residency and replacement policies to produce management footprints that can expose sensitive prompt information, identifying a previously overlooked privacy attack surface in LLM inference.

    \item \textbf{Attacks under Restricted Observability.}
    We develop two independent observation paths that exploit exported management metadata and anonymous shared-GPU activity without accessing complete internal management traces. These paths support four attack variants targeting coarse-grained prompt attribute inference and fine-grained structured semantic recovery.

    \item \textbf{Cross-System Evaluation and Leakage Characterization.}
    We implement and evaluate KvTrail on three representative KV-selection systems, each paired with a different LLM. Metadata- and hardware-based attacks achieve up to 96\% and 90\% prompt-domain inference accuracy, respectively, while structured semantic recovery is demonstrated on Quest-Llama. Notably, CPU-GPU transfer-contention observations alone achieve 85.2\% domain accuracy, establishing that offloading activity itself constitutes a substantial leakage signal. 

    \item \textbf{Mitigation and Security Insights.}
    We investigate fixed-budget loading obfuscation and dynamic timing perturbation to reduce the information exposed by KV-cache management. Our evaluation reveals a trade-off between leakage suppression and inference latency, and shows that substantial leakage can persist under defense-aware attacks. These findings highlight the need to protect not only cached KV data but also the management decisions and data movements governing its use. 
\end{itemize}

\section{Background and Related Work}

\subsection{KV-Cache Offloading and Management}
\label{subsec:2.1}

Autoregressive LLM inference consists of prefill and decoding. During prefill, the model computes and caches the key-value (KV) states of input tokens. During decoding, it reuses these states for attention computation while appending KV states for newly generated tokens. To alleviate the growing GPU memory burden, CPU-GPU KV-cache offloading stores part of the cache in CPU memory and transfers required states to the GPU on demand~\cite{Sheng23ICML,lee2024infinigen}. The cache manager tracks GPU residency and coordinates data loading and replacement~\cite{Kwon2023SOSP}.

We describe KV management using logical blocks. At a given execution step $t$, consider the current context containing $N_{\mathrm{tok}}$ tokens. At layer $\ell$, let $B_{\ell}=\{b_{\ell,1},\ldots,b_{\ell,M}\}$ denote the corresponding set of logical KV blocks. Each block holds at most $\beta$ tokens, giving $M=\lceil N_{\mathrm{tok}}/\beta\rceil$. The dependence of $N_{\mathrm{tok}}$, $M$, and $B_{\ell}$ on the execution state is left implicit for notational simplicity. Let $S_{\ell,t}\subseteq B_{\ell}$ denote the previously computed KV blocks requested for GPU-side computation, and let $R_{\ell,t}\subseteq B_{\ell}$ denote the GPU-resident blocks. Assuming that each requested nonresident block has a valid CPU backing copy, the HIT and LOAD block sets are
\begin{equation}
    H_{\ell,t}=S_{\ell,t}\cap R_{\ell,t},
    \qquad
    L_{\ell,t}=S_{\ell,t}\setminus R_{\ell,t}.
    \label{eq:kv-hit-load}
\end{equation}

Here, $H_{\ell,t}$ contains blocks reused from GPU memory, while $L_{\ell,t}$ contains blocks loaded from CPU memory. In this study, EVICT denotes GPU-slot release, covering capacity-triggered evictions and release of nonpersistent GPU copies. Evicting a block with a valid CPU copy does not necessarily require transferring its contents back to the CPU. Together, block accesses, residency changes, and the ordering and timing of HIT, LOAD, and EVICT operations characterize the internal KV management history.

\subsection{Query-Driven KV Selection}

Query-driven KV selection exploits the sparsity of attention, whereby a subset of previously computed KV states contributes most to the current computation~\cite{Quest,lee2024infinigen,Retrieval}. For each attention head, the attention query guides the selection of relevant historical keys and values, either directly or through prediction. Since the query depends on the input and the model's evolving context, different user prompts can induce different KV access demands.

Selection mechanisms operate at different granularities, including KV entries and pages, and employ techniques such as query-aware ranking, predictive prefetching, and vector retrieval~\cite{Quest,lee2024infinigen,Retrieval,Xie26HiSparse,Zhao26SPINHierarchical}. However, selecting KV states does not necessarily entail CPU-to-GPU transfers. RetrievalAttention, for example, performs retrieval and partial attention on the CPU during decoding~\cite{Retrieval}. Accordingly, $S_{\ell,t}$ in Subsection~\ref{subsec:2.1} includes only KV blocks requested for GPU-side computation; CPU-side accesses do not constitute the GPU-side HIT or LOAD operations defined above.

\subsection{Output- and State-Based Prompt Leakage}

Prior work has investigated prompt leakage through application interactions and exposed model representations. Black-box prompt-stealing attacks infer hidden prompts from service responses or adversarial queries~\cite{Yang25USENIX,Tan25SP,Hui24CCS}. Related studies extend prompt inference to generated multimodal content~\cite{Shen24USENIX,Ye25USENIX}. These approaches commonly exploit visible outputs or repeated service interactions, with several targeting hidden system or service prompts rather than other users' private requests.

Other attacks recover sensitive inputs through access to the contents of intermediate model states. Dong et al.~\cite{Dong25USENIX} investigate inversion of internal LLM representations, while Shadow in the Cache~\cite{Luo26NDSS} reconstructs inputs from KV tensor contents.

\subsection{Execution-Based Side Channels}

Execution side channels reveal information through observable system behavior rather than protected data contents. Prior research has demonstrated software-state and hardware-contention side channels, including OS cache observations, GPU cache and TLB probing, and PCIe contention~\cite{Maar25NDSS,Neela26NDSS,Zhang23CCS,jin2026NDSS,tan2021invisible}.

In LLM serving, PROMPTPEEK~\cite{Wu25NDSS} exploits shared-prefix caching behavior, while encrypted-traffic attacks infer generated response information from observable communication patterns~\cite{Weiss24USENIX,Li26USENIX}. Other studies exploit token-embedding accesses or input-dependent expert activation to infer private information~\cite{Gao25USENIX,Ding25CCS}.

Most closely related, SparLeak~\cite{Chen26SparLeak} exploits GPU memory-access patterns induced by sparse attention to infer query attributes and recover generated tokens. KvTrail instead investigates the management footprints arising when query-dependent KV demands interact with CPU-GPU cache residency and replacement, determining whether KV states are reused, transferred, or evicted. It characterizes privacy leakage through two distinct observation paths: exported management metadata and anonymous shared-GPU activity, without accessing KV tensor contents or, in the hardware path, logical KV-block identities. Table~\ref{tab:related-work-comparison} in Appendix~\ref{app:related-work-comparison} compares representative approaches by their leakage signals, adversarial observation conditions, and inference targets.

\section{System Model}
\label{sec:system_model}

\subsection{Target System}
\label{subsec:target_system}

We consider an LLM inference service that combines CPU-GPU KV-cache offloading with query-driven KV selection. A legitimate user, referred to as the victim, submits a private prompt $p$ to the service and receives a generated response. The inference worker processes the prompt during prefill and generates output tokens during decoding, maintaining KV states across CPU and GPU memory to accommodate long contexts.

During inference, the KV selector identifies previously computed states relevant to the current attention computation. Depending on the backend, selected states may be processed on the CPU or requested for GPU-side computation. For GPU-side requests, the cache manager reuses resident states, loads nonresident states from CPU memory, and reclaims GPU cache slots when necessary. These accesses and residency changes produce an internal management history that records block accesses, residency transitions, and the ordering and timing of HIT, LOAD, and EVICT operations.

The inference worker and its KV storage are trusted. In deployments that export runtime management information, a trusted metadata publisher may forward selected records to a separately deployed consumer. These records can expose aspects of internal KV management without containing prompt text or KV tensor values. The adversarial observation conditions are defined below.

\subsection{Threat Model}
\label{sec:threat_model}

\noindent\textbf{Adversary Goals.}
The adversary aims to infer private information about the victim's prompt from KV-cache management behavior without directly accessing the prompt, generated response, or KV tensor contents. We consider two inference objectives at different granularities.

\begin{itemize}[leftmargin=*]
    \item \emph{Prompt attribute inference} identifies the prompt's coarse-grained domain. Let $y(p)\in\mathcal{Y}$ denote the domain label of prompt $p$, where $\mathcal{Y}$ is the set of candidate domains. In our evaluation, these domains comprise medical, financial, legal, and code-related requests.

    \item \emph{Prompt semantic recovery} further infers structured semantic information. We represent the target semantics as $z(p)=(d(p),i(p),a(p),\kappa(p))$, where $d(p)$, $i(p)$, $a(p)$, and $\kappa(p)$ denote the prompt's domain, intent, sensitive-attribute label, and sensitive-keyword label, respectively, with $y(p)=d(p)$. This task recovers semantic labels rather than the original prompt text.
\end{itemize}

\noindent\textbf{Adversary Capabilities.}
We consider two independent observation conditions, denoted by $c\in\{\mathrm{meta},\mathrm{hw}\}$.

\begin{itemize}[leftmargin=*]
    \item \emph{Software metadata observer.}
    The adversary compromises a separately deployed metadata consumer, such as an event subscriber or management-log archive. In our experiments, instrumentation exports a designated block-level view from each system's native KV-management paths to this consumer. The instrumented export defines the evaluated metadata view, which includes request associations, layer and logical-block identifiers, management operations, timestamps, and residency information. The adversary has read-only access to these records but cannot access the inference worker's private memory, request payloads, generated responses, or KV storage. Subsection~\ref{subsec:sw_meta} describes the corresponding acquisition procedure.

    \item \emph{Hardware side-channel observer.}
    The adversary runs a separate process on the same physical GPU as the victim's inference workload. It can launch its own GPU computation, CPU-to-GPU transfers, and page-level probes, but cannot directly inspect victim memory or management records. Its online observations consist of its own transfer latencies, computation-probe timings, and page-probe responses. These measurements provide indirect, noisy evidence of GPU activity without revealing logical KV-block identities.
\end{itemize}

\noindent\textbf{Background Knowledge and Profiling.}
The adversary can collect observations from known auxiliary prompts under the corresponding observation condition to train privacy inference models. Let $p_j$ denote an auxiliary prompt and $o_c^{(j)}$ its corresponding observation through channel $c$. The training datasets for the two inference objectives are
\begin{equation}
\begin{aligned}
    \mathcal{D}_{\mathrm{A}}^{(c)}
    &=\left\{
        \left(o_c^{(j)},y(p_j)\right)
      \right\}_{j=1}^{N_{\mathrm{A}}},\\
    \mathcal{D}_{\mathrm{S}}^{(c)}
    &=\left\{
        \left(o_c^{(j)},z(p_j)\right)
      \right\}_{j=1}^{N_{\mathrm{S}}},
\end{aligned}
\label{eq:attack-datasets}
\end{equation}
where $N_{\mathrm{A}}$ and $N_{\mathrm{S}}$ denote the respective numbers of auxiliary samples. These datasets support the channel-specific inference models described in Subsection~\ref{subsec:trace_train}, with online predictions defined in Subsection~\ref{subsec:online}.

For the evaluated hardware setting, the adversary additionally knows the target request's submission time with an error of at most 1\,ms, the configured GPU-resident KV-pool capacity, and the approximate input context-length range (1K-4K tokens). The experimenter establishes an initially empty KV pool by restarting the inference service before measurement. This initialization is an experimental control condition rather than an adversarial capability. Ground-truth records from victim tests are reserved for external evaluation and excluded from the hardware attacker's online observation and inference pipeline.

\section{KvTrail: Attack Design}
\label{sec:attack_methodology}

\subsection{Design Rationale and Overview}
\label{subsec:framework}

KvTrail investigates how the privacy-relevant behavior of CPU-GPU KV-cache management can be exploited through observations available to an adversary. The central design insight is that exploiting this leakage does not necessarily require recovering the complete internal management history. Instead, different observation channels can preserve different aspects of the underlying activity, which may remain informative about private prompts. KvTrail therefore develops two independent acquisition paths and a corresponding privacy-inference pipeline for each.

For a victim prompt $p$, we represent the internal KV-management history as an ordered sequence
\begin{equation}
    \mathcal{T}(p)=
    \left\langle
        (\ell_r,b_r,\omega_r,\tau_r)
    \right\rangle_{r=1}^{m},
    \label{eq:management-trace}
\end{equation}
where $m$ is the number of events, and each tuple records the layer $\ell_r$, logical KV-block identifier $b_r$, operation $\omega_r\in\{\mathrm{HIT},\mathrm{LOAD},\mathrm{EVICT}\}$,
and timestamp $\tau_r$. This sequence characterizes internal KV management; neither observation path assumes access to its complete event history.

\begin{figure*}[t]
    \centering
    \includegraphics[width=0.95\textwidth]{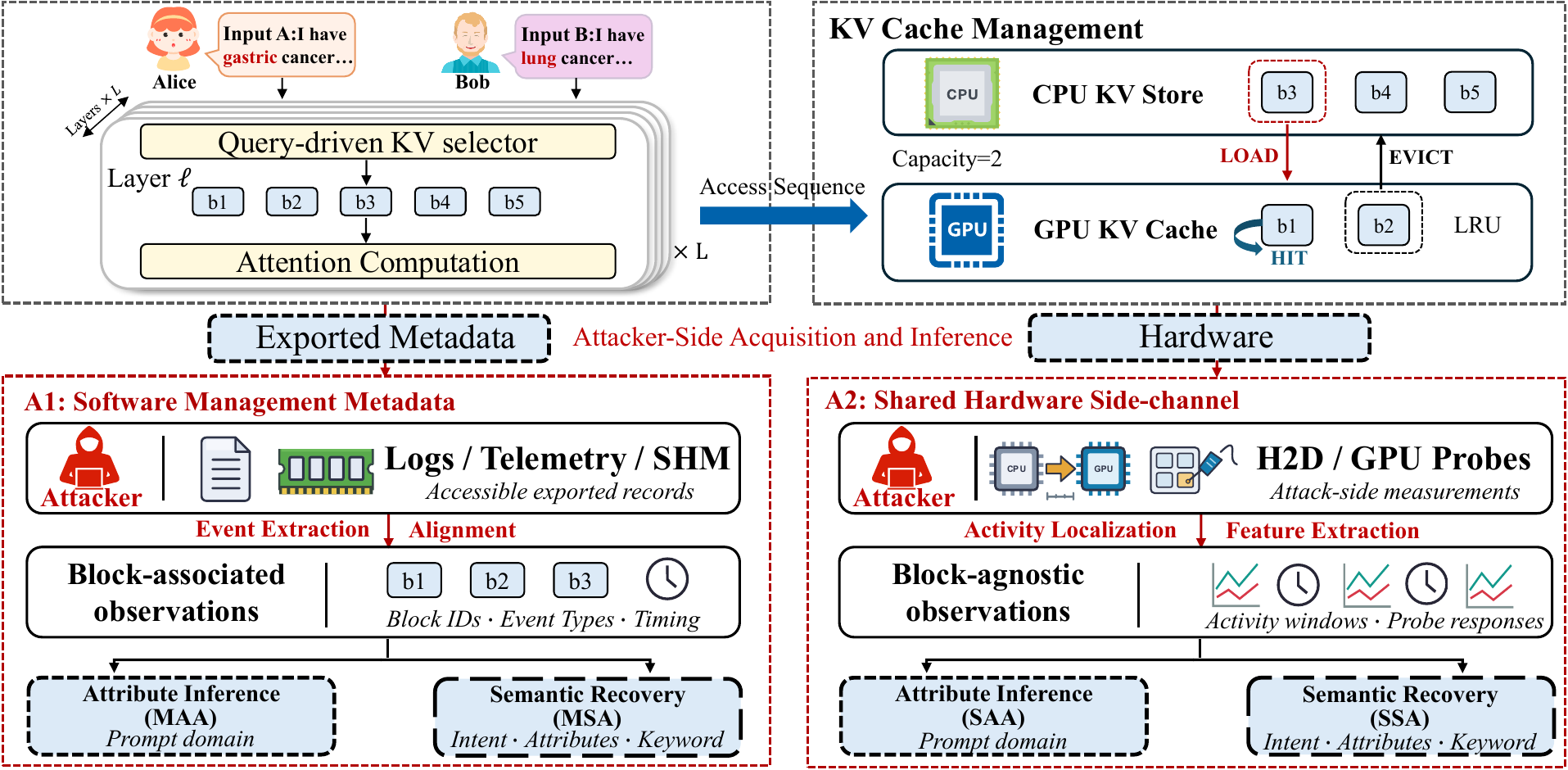}
    \caption{\textbf{Overview of KvTrail.} Input-dependent KV-cache management generates internal reuse, loading, and eviction events. KvTrail exploits two independent observation paths: correlating exported software metadata to reconstruct block-associated management activity, and extracting anonymous activity patterns through shared-GPU probing. Each path supports prompt attribute inference and structured semantic recovery.}
    \label{fig:KvTrail}
\end{figure*}

KvTrail obtains two distinct views of this activity. The \emph{software metadata path} correlates exported management records to recover block-associated operations and residency changes. The \emph{hardware side-channel path} uses attacker-side measurements of shared GPU resources to extract anonymous activity patterns. While the former retains available logical block identities, the latter relies on temporal and aggregate activity without identifying individual victim KV blocks. Figure~\ref{fig:KvTrail} illustrates these two paths and their subsequent inference processes.

Both paths follow an offline profiling and online inference workflow. During profiling, the adversary executes known auxiliary prompts, collects observations through the corresponding channel, and learns associations between management activity and prompt labels. During online inference, the adversary applies the same observation and feature-extraction procedures to a victim request and predicts either its coarse-grained domain or semantic information. The two observation paths and two inference tasks yield four attack variants: MAA, MSA, SAA, and SSA.

\subsection{Software Metadata Trace Acquisition}
\label{subsec:sw_meta}

The software path uses the restricted management view available to the compromised metadata consumer defined in Section~\ref{sec:threat_model}. In our evaluation, instrumentation exports designated fields from the existing CPU-GPU KV-management paths without changing KV selection, transfer, or replacement decisions.
The exported information comes from management logs, telemetry, and shared-memory (SHM) metadata. These sources provide complementary views of execution. Logs record explicit management events and their timestamps, whereas telemetry and SHM describe block identities, residency states, and changes in management state. KvTrail correlates them to construct a request-level observation containing both temporal event information and block-associated activity.

\subsubsection{Temporal Event Extraction}

KvTrail first extracts available HIT, LOAD, and EVICT records from the exported logs. Each record associates an operation with its request, execution step or layer, logical block identifier, and timestamp, subject to the fields present in the exported view. Explicit records provide direct evidence of the operations recorded by the publisher.

Periodic state snapshots provide a different form of evidence. Although they may not record individual operations, changes between snapshots reveal which blocks entered or left GPU residency during a sampling interval.

For layer $\ell$, let $R_{\ell}^{(j)}$ denote the set of previously computed, CPU-backed KV blocks resident on the GPU at snapshot time $s_j$. KvTrail computes the net additions and removals between successive snapshots:
\begin{equation}
    \widehat{L}_{\ell,j}
    =R_{\ell}^{(j)}
      \setminus R_{\ell}^{(j-1)}, \quad
    \widehat{E}_{\ell,j}
    =R_{\ell}^{(j-1)}
      \setminus R_{\ell}^{(j)}.
\label{eq:metadata-differencing}
\end{equation}
After excluding allocation, request-completion, and cleanup effects, these sets provide interval-level evidence of LOAD and EVICT activity. Snapshot differencing, however, cannot identify operations that leave no net residency change, nor can it determine the exact order and timestamps of events occurring between consecutive snapshots. HIT activity is obtained from explicit access records or available access counters, since repeated reuse need not change residency.

\subsubsection{Spatial Trace Correlation}

KvTrail correlates exported management events and residency snapshots using request associations, layer indices, logical block identifiers, and observation times. Explicit events retain their recorded timestamps and ordering, whereas snapshot-derived transitions remain associated with their sampling intervals.

The aligned records form the request-level observation $o_{\mathrm{meta}}$, combining block-associated access and residency information without treating snapshot-derived evidence as exact event logs. Additional parsing and alignment details appear in Appendix~\ref{app:metadata-details}.

\subsection{Hardware Side-Channel Trace Acquisition}
\label{subsec:hw_side}

The hardware path considers a co-resident GPU process without access to management metadata or victim KV-block identities. Unlike software records, hardware measurements do not explicitly identify cache operations. KvTrail therefore extracts activity patterns from the effects of victim execution on shared resources.

The design uses three sources of attacker-side information. H2D transfer timing provides evidence of shared transfer contention; computation-probe timing helps identify concurrent GPU activity; and page-probe responses supply additional anonymous hardware observations~\cite{tan2021invisible,jin2026NDSS,Gu26USENIX}. KvTrail aligns these signals in time and derives features that characterize management-related activity without requiring a mapping from probe pages to victim KV blocks.

\subsubsection{Temporal Activity Identification}
\label{subsubsec:temporal_activity}
\leavevmode\par
\noindent\textbf{Transfer activity probing.} When an inference worker transfers KV states from CPU memory to the GPU, its transfers may contend with an adversary's own H2D operations. KvTrail exploits this effect by periodically issuing fixed-size H2D copies and recording their completion latency using CUDA Events.
Let $T_{\mathrm{copy},i}$ denote the completion latency of probe $i$, and let $T_{\mathrm{normal}}$ denote the reference latency established during offline calibration. The excess latency is
\begin{equation}
    \Delta T_i
    =
    T_{\mathrm{copy},i}-T_{\mathrm{normal}}.
    \label{eq:latency-increase}
\end{equation}

KvTrail uses $\Delta T_i$ as an inference feature and detects candidate transfer-activity segments from the absolute probe latency. In the evaluated configuration, the adversary issues $1$\,KB probes at $1$\,ms intervals. Offline calibration yields
$T_{\mathrm{normal}}\approx150\,\mu\mathrm{s}$,
and the detector uses
$T_{\mathrm{copy},i}>200\,\mu\mathrm{s}$
as its activity threshold.

\begin{figure}[t]
    \centering
    \includegraphics[width=0.75\linewidth]{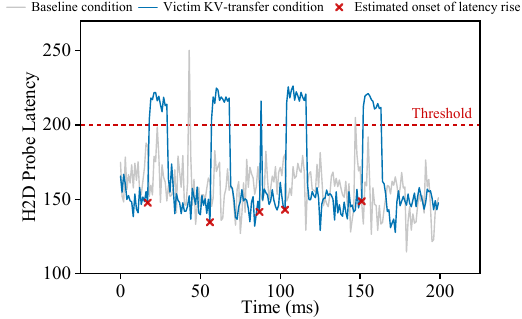}
    \caption{Attacker-side H2D probe latency under the victim KV-transfer
    condition (blue) and baseline condition (gray).
    Red markers indicate estimated onsets of candidate transfer-activity
    segments. Detection requires at least three consecutive samples above
    the $200\,\mu\mathrm{s}$ absolute-latency threshold (dashed line).}
    \label{fig:h2d-latency}
\end{figure}

To reduce the influence of isolated latency spikes, KvTrail identifies a candidate transfer-activity segment only after at least three consecutive samples satisfy $T_{\mathrm{copy},i}>200\,\mu\mathrm{s}$. Thresholds are calibrated using attacker-controlled auxiliary executions and fixed before testing. Victim reference logs are not used during online activity detection.

Figure~\ref{fig:h2d-latency} shows measured H2D probe latencies under baseline and victim KV-transfer conditions, together with the estimated high-latency onset times. These onset estimates are subject to temporal
localization error and do not denote exact LOAD start times. The detected segments represent candidate transfer activity rather than verified KV LOAD events, since unrelated transfers and GPU scheduling may also affect probe latency.

\noindent\textbf{Computation activity probing.}
KV states already resident on the GPU may participate in attention computation without requiring an H2D transfer. Consequently, transfer measurements alone do not characterize all GPU execution activity relevant to cache reuse.

KvTrail supplements H2D measurements by timing a lightweight matrix-multiplication kernel in a separate CUDA stream. Variations in its execution latency provide evidence of concurrent GPU activity. When such activity occurs without a sustained H2D response, KvTrail marks the interval as a candidate HIT-related activity window.

This label does not establish that a specific KV block was reused. Rather, it captures GPU activity without detected transfer contention, which can provide additional information about execution behavior. Combining computation and transfer timing allows KvTrail to distinguish these candidate activity patterns for subsequent feature extraction.

\noindent\textbf{Target-request localization.}
The continuous physical measurements may contain activity from several requests or unrelated GPU operations. To associate an observation with the intended victim request, KvTrail uses the target submission time available under the threat model as a temporal anchor.

Starting from this timestamp, KvTrail searches for the first sustained H2D activity segment as a candidate onset of request-associated transfer activity. It then searches for a return to baseline followed by an idle interval to estimate the end of the observation window. In the evaluated implementation, the idle-gap threshold is $20$\,ms.

These boundaries are inferred from attacker-side measurements rather than obtained from internal request records. In particular, the absence of detected H2D activity does not necessarily indicate that decoding has finished, because computation may continue without additional KV transfers. The localized interval therefore represents an estimated activity window rather than the complete request lifetime.

If KvTrail cannot reliably localize the target interval, or if overlapping activity makes its association ambiguous, the attempt is treated as a localization failure. Appendix~\ref{app:hardware-probe-config} provides the complete segmentation and calibration settings.

\subsubsection{Page Probing and Eviction-Pressure Estimation}
\label{sec:spatial_recon}
\leavevmode\par
\noindent\textbf{Page-probe responses.}
Transfer and computation timing provide temporal evidence of activity but do not expose victim KV-block identities. KvTrail therefore uses page-level probing to obtain additional anonymous responses from shared GPU resources.

The adversary allocates probe pages within its own address space. Each measurement round applies a fixed auxiliary-buffer access sequence before probing~\cite{jin2026NDSS}. Each probe invocation launches one kernel that scans all $64$ pages and produces a single completion-latency measurement.
This measurement covers the entire kernel invocation, not individual page accesses.

For statistical window $W_j$, let $\mathbf{u}_j$ denote the collection of encoded page-probe responses assigned to that window. KvTrail constructs these responses using calibrated latency thresholds and retains their temporal variation as part of its hardware observation. The encoding procedure appears in Appendix~\ref{app:hardware-probe-config}.
Since no validated mapping connects individual probe responses to victim logical KV blocks, KvTrail does not interpret $\mathbf{u}_j$ as a block-access bitmap. Instead, these responses provide anonymous information complementary to the transfer and computation measurements.

\noindent\textbf{Replacement-pressure estimation.}
Cache eviction presents a different observation problem. Reclaiming a GPU cache slot does not necessarily trigger a distinct CPU-GPU transfer, particularly when the evicted block already has a valid CPU copy. KvTrail therefore derives a heuristic feature intended to summarize potential replacement pressure rather than directly observing individual EVICT events.

Let $N_{\mathrm{batch}}(\tau)$ denote the cumulative number of candidate H2D-activity batches detected since observation began, where $\tau$ denotes continuous observation time. Detection uses the activity detector described in Section~\ref{subsubsec:temporal_activity}. This quantity counts detected activity batches rather than transferred KV blocks. KvTrail constructs
\begin{equation}
    \widehat{P}(\tau)
    =
    \max\{0,N_{\mathrm{batch}}(\tau)-\theta\},
    \label{eq:eviction-pressure}
\end{equation}

where $\theta$ is a threshold expressed in detected H2D-batch units. In the evaluated implementation, its numerical value is set equal to the configured number of GPU KV slots, $C_{\mathrm{slot}}$. This heuristic setting does not define a physical conversion between detected batches and KV slots. The evaluation uses the controlled initialization defined in Section~\ref{sec:threat_model}.

Accordingly, $\widehat{P}(\tau)$ represents the nonnegative excess of the cumulative detected-batch count over $\theta$ and serves as a replacement-pressure proxy. It does not count or identify evicted KV blocks.

Appendix~\ref{app:hardware-probe-config} defines its window-level assignment. Section~\ref{subsubsec:hw_recovery} (Table~\ref{tab:hw_trr}) evaluates the resulting activity windows against reference eviction windows.

\subsubsection{Block-Agnostic Observation Construction}

KvTrail aligns the acquired hardware signals using a common temporal reference. It partitions the localized observation interval into non-overlapping statistical windows
$W_j=(a_j,b_j]$.

For each window, KvTrail summarizes H2D latency and candidate transfer segments, computation-probe activity, anonymous page-probe responses, and the replacement-pressure feature. In addition to activity counts, it retains temporal statistics such as segment duration and inter-segment gaps, enabling the representation to capture differences in both activity intensity and timing.

We denote the resulting hardware observation by $o_{\mathrm{hw}}$. It consists of attacker-measured signals and their derived anonymous statistics, without logical KV-block identifiers or evaluator-only management records. The representation is therefore block-agnostic, unlike the block-associated observation $o_{\mathrm{meta}}$.

The meaning of these measurements also depends on the target system's execution path. For example, RetrievalAttention performs CPU-side retrieval and partial attention during decoding~\cite{Retrieval}. KvTrail treats actual CPU-to-GPU KV transfers as potential transfer activity, without interpreting CPU-side attention or query/result transfers as KV LOAD operations. The observed activity thus reflects the backend operations present in the evaluated execution.

\subsection{Trace Representation and Offline Training}
\label{subsec:trace_train}
\label{sec:feature_rep}

KvTrail converts each channel's observations into a fixed-dimensional representation for supervised privacy inference. For $c\in\{\mathrm{meta},\mathrm{hw}\}$, we define
\begin{equation}
    \mathbf{x}_c=\Phi_c(o_c),
    \label{eq:feature-representation}
\end{equation}
where $\Phi_c$ denotes channel-specific preprocessing and feature extraction.

\noindent\textbf{Channel-specific features.} Metadata features summarize available block identities, access frequencies, management operations, residency changes, and event timing. Hardware features instead characterize H2D latency, transfer-activity counts and durations, inter-segment gaps, candidate computation activity, anonymous page-probe responses, and the replacement-pressure proxy. The latter contain no victim logical block identities.

\noindent\textbf{Temporal encoding.}
Observations are organized into $10$\,ms statistical windows. We retain at most $J_{\max}=512$ windows per request, corresponding to a maximum observation horizon of $5.12$\,s. For hardware observations, this interval begins at the estimated activity onset. Shorter sequences are padded to $J_{\max}$ windows with an associated mask. Longer sequences are truncated to the first $J_{\max}$ windows. The resulting fixed-length representation need not cover the entire decoding phase.

\noindent\textbf{Offline training.}
KvTrail trains channel-specific Random Forest classifiers using the labeled auxiliary datasets defined in Section~\ref{sec:threat_model}. The evaluated classifiers use $100$ estimators and a maximum depth of $10$. Training and test prompts have disjoint underlying source records.

For attribute inference, $f_{\mathrm A}^{(c)}$ predicts one of four prompt domains. Semantic recovery uses a separately trained domain classifier followed by domain-specific classifiers for intent, sensitive attributes, and keyword. Each domain has three intent classes, $60$ sensitive-attribute classes, and $60$ single-label keyword classes. During online inference, the downstream classifiers are selected using the predicted domain, as detailed next.

\subsection{Online Inference and Semantic Output}
\label{subsec:online}

During online inference, the adversary obtains a victim observation $o_c$ through the available channel and applies the same feature mapping $\Phi_c$ used during offline training.

For prompt attribute inference, KvTrail predicts
\begin{equation}
    \widehat{y}
    =
    f_{\mathrm{A}}^{(c)}(\mathbf{x}_c).
    \label{eq:online-attribute}
\end{equation}
The metadata path implements MAA, whereas the hardware path implements SAA.

For prompt semantic recovery, $f_{\mathrm{D}}^{(c)}$ is trained separately from $f_{\mathrm{A}}^{(c)}$ using the domain labels in $\mathcal{D}_{\mathrm{S}}^{(c)}$. During online inference, KvTrail uses this classifier to predict $\widehat{d}$ from $\mathbf{x}_c$ and invokes the semantic classifiers for that predicted domain:
\begin{equation}
    \widehat{d}
    =f_{\mathrm{D}}^{(c)}(\mathbf{x}_c), \quad
    \widehat{z}
    =\bigl(
        \widehat{d},
        f_{\mathrm{I},\widehat{d}}^{(c)}(\mathbf{x}_c),
        f_{\mathrm{a},\widehat{d}}^{(c)}(\mathbf{x}_c),
        f_{\kappa,\widehat{d}}^{(c)}(\mathbf{x}_c)
      \bigr).
\label{eq:online-semantic}
\end{equation}

Here, the downstream classifiers use the predicted domain $\widehat{d}$ rather than the victim's ground-truth domain. An incorrect domain prediction may therefore affect the remaining semantic components. This pipeline implements MSA through the metadata path and SSA through the hardware path.
The predicted components form a structured semantic representation of the victim prompt. KvTrail can insert these labels into a fixed natural-language template for qualitative illustration, but the connective text is not independently reconstructed from the victim input. Accordingly, the evaluation measures semantic-slot accuracy rather than verbatim prompt reconstruction.

\section{Experimental Evaluation}
\label{sec:evaluation}


\subsection{Experimental Setup}
\label{subsec:setup}

\subsubsection{Target Systems and Implementation}
\label{subsec:system_config}

We evaluate three system-model configurations: Quest with Llama-2-7B~\cite{Touvron23arXiv}, InfiniGen with Mistral-7B~\cite{Albert23arXiv}, and RetrievalAttention with Qwen2.5-7B-Instruct~\cite{An25arXiv}. They represent query-aware KV-page selection, predictive KV prefetching, and vector retrieval, respectively. This diversity allows us to examine management-related leakage across different KV-selection mechanisms rather than a single implementation.

\noindent\textbf{Implementation boundary.}
We instrument the existing CPU-GPU KV-management paths to record native access requests and their associated management operations. The recording hooks do not change selection decisions, attention computation, transfer or replacement policies, or KV data layouts. Table~\ref{tab:impl_mapping} summarizes the native operations represented by HIT, LOAD, and EVICT in each system.

\begin{table}[t]
  \centering
  \captionsetup{font=normalsize,labelfont=bf,textfont=normalfont,
    justification=centering,singlelinecheck=false,skip=4pt}
  \caption{Mapping native KV-management operations to HIT, LOAD, and EVICT.}
  \label{tab:impl_mapping}
  \begingroup
  \fontsize{8}{9}\selectfont
  \setlength{\tabcolsep}{2.2pt}
  \setlength{\extrarowheight}{0pt}
  \renewcommand{\arraystretch}{1.0}
  \setlength{\arrayrulewidth}{0.35pt}
  \setlength{\doublerulesep}{1.4pt}
  \arrayrulecolor{black}
  \newcommand{\KvSystemName}[1]{%
    \raisebox{-.5\baselineskip}[0pt][0pt]{%
      \parbox[t]{\linewidth}{\raggedright\strut #1\strut}}}
  \renewcommand{\tabularxcolumn}[1]{p{#1}}
  \begin{tabularx}{\columnwidth}{
    >{\raggedright\arraybackslash}p{0.20\columnwidth}
    *{3}{>{\raggedright\arraybackslash}X}}
    \Xhline{0.7pt}
    \rowcolor{white}
    \textbf{System} & \textbf{HIT} & \textbf{LOAD} & \textbf{EVICT} \\
    \hline\hline
    \rowcolor{black!6}
    \KvSystemName{Quest}
      & GPU-resident KV-page reuse
      & Selected KV-page transfer
      & GPU KV-slot release \\
    \rowcolor{white}
    \KvSystemName{InfiniGen}
      & GPU-resident KV-entry reuse
      & KV-entry prefetch
      & GPU KV-slot release \\
    \rowcolor{black!6}
    Retrieval\newline Attention
      & GPU-resident KV reuse
      & Fixed-context KV transfer (prefill)
      & GPU KV-slot release \\
    \Xhline{0.7pt}
  \end{tabularx}
  \par\vspace{2pt}
  \noindent\parbox{\columnwidth}{%
    \fontsize{8}{9}\selectfont\raggedright
    LOAD denotes actual CPU-to-GPU KV transfer.
    EVICT denotes the release of GPU KV residency; for RetrievalAttention,
    this includes layerwise release of nonpersistent GPU KV copies.
    RetrievalAttention transfers fixed-context KV states layerwise during
    prefill; its decoding preserves CPU-side retrieval and partial attention.
    Query/result transfers and request-completion cleanup are excluded from
    LOAD and EVICT, respectively. Native selection and replacement policies
    remain unchanged.\par}
  \endgroup
\end{table}

Experiments run on a bare-metal Linux machine equipped with an NVIDIA GeForce RTX 4090 (24\,GB) and an Intel Core i9-14900K (24 cores), using NVIDIA driver 595.71.05 and CUDA Toolkit 12.4.1. The victim and hardware observer execute in separate processes with separate CUDA contexts. Unless otherwise stated, we use 16-token logical KV blocks and a 20\% GPU-residency budget. Input context lengths range from approximately 1K to 4K tokens.

\noindent\textbf{Observation isolation.}
Each attack uses only the channel-specific observations defined in Section~\ref{sec:threat_model}. Victim prompts, outputs, KV tensor contents, and evaluator-only management records are excluded from online acquisition and inference. Hardware thresholds are calibrated on disjoint auxiliary
executions before testing, under the known request-timing and controlled cache-initialization conditions specified in the threat model.


\subsubsection{Datasets and Prompt Settings}

We construct evaluation workloads from MedQuAD, FinQA, CUAD, and CodeXGLUE, corresponding to medical, financial, legal, and code-related requests. Prompt attribute inference uses these four domains as classification labels. For semantic recovery, each prompt is additionally annotated with an intent, a sensitive-attribute label, and a single sensitive-keyword label, following the target representation in Section~\ref{sec:threat_model}. Each domain contains three intent classes, 60 sensitive-attribute classes, and 60 keyword classes.

We evaluate three input-structure conditions. \emph{Templated prompts} place task-specific information into predefined slots; \emph{unstructured prompts} use freer wording without a fixed field layout; and \emph{cross-template prompts} use testing templates absent from the auxiliary training data. For templated and unstructured inputs, we consider short and long prompts averaging approximately 1,000 and 3,000 tokens, respectively. These conditions yield five evaluation settings: short templated, long templated, short unstructured, long unstructured, and cross-template.
Within each length setting, templated prompts from all four domains share the same background text, syntactic shell, and slot layout, with domain-specific task or secret content inserted into corresponding fields. This design reduces formatting differences that could otherwise dominate domain classification. We allocate 3,000 training prompts and 1,000 test prompts per domain, with disjoint underlying source records.
The resulting experiments assess closed-set inference over the evaluated domains and semantic labels. Cross-template testing examines generalization to unseen templates.


\subsubsection{Evaluation Metrics}
\label{subsec:metrics}

\noindent\textbf{Trace Recovery Rate (TRR).}
We evaluate the agreement between acquired management observations and externally recorded reference events using one-to-one matching. We report the F1-score
\[
\mathrm{TRR}
=
\frac{2\mathrm{TP}}
{2\mathrm{TP}+\mathrm{FP}+\mathrm{FN}}
\times100\%.
\]

The matching criteria reflect the distinct granularity of the two channels. For software metadata, a match requires agreement in operation type, logical KV-block identifier, and event timing. For hardware observations, consecutive reference events of the same type separated by less than 50\,ms are merged into activity windows. A predicted window matches a reference when their operation types agree and their intervals overlap. Matching is one-to-one, with conflicts resolved chronologically.

We compute the metrics independently for each system configuration and report their macro-averages. Metadata TRR measures block-associated event matching, whereas hardware TRR measures operation-window matching without block identities. The two values should therefore not be interpreted as equivalent reconstruction accuracies.

\noindent\textbf{Attribute Inference Attack Success Rate (AI-ASR).}
Let $N_{\mathrm{test}}$ denote the number of test prompts in the current evaluation setting.
For observation channel $c\in\{\mathrm{meta},\mathrm{hw}\}$, the attribute inference attack success rate is
\begin{equation}
\mathrm{AI\mbox{-}ASR}^{(c)}
=
\frac{1}{N_{\mathrm{test}}}
\sum_{j=1}^{N_{\mathrm{test}}}
\mathbf{1}\!\left[
\widehat{y}_c^{(j)}=y(p_j)
\right]
\times100\%,
\label{eq:ai-asr}
\end{equation}
where $\widehat{y}_c^{(j)}$ is the predicted domain and $\mathbf{1}[\cdot]$ is the correctness indicator. For balanced four-domain label prediction, uniform random guessing provides a reference accuracy of 25\%.

\noindent\textbf{Semantic Recovery Attack Success Rate (SR-ASR).}
We score the domain, intent, sensitive-attribute, and sensitive-keyword slots individually. Let $r_{j,s}^{(c)}$ indicate whether slot $s$ is correctly predicted for prompt $j$. The aggregate metric is
\begin{equation}
\mathrm{SR\mbox{-}ASR}^{(c)}
=
\frac{1}{4N_{\mathrm{test}}}
\sum_{j=1}^{N_{\mathrm{test}}}
\sum_{s\in\{\mathrm{D,I,A,K}\}}
r_{j,s}^{(c)}
\times100\%.
\label{eq:sr-asr}
\end{equation}

SR-ASR is the equally weighted mean accuracy of the four semantic slots, not the probability of recovering all four slots jointly. Keywords are evaluated as single-label predictions; a keyword label may contain multiple words but is scored as one complete label. Connective text inserted by the semantic template is excluded from scoring. The metric does not measure verbatim prompt reconstruction.

Unless otherwise specified, attack accuracy is measured through the complete online acquisition and prediction pipeline. Hardware attempts that cannot be localized or are ambiguously associated with overlapping requests remain in the denominator and are counted as unsuccessful.


\subsection{Management Observation Quality}
\label{subsec:trace_recovery}

We first examine recoverable information through the two acquisition paths before evaluating their privacy implications. Observation quality is measured using 1,000 auxiliary prompts across the three system configurations, with complete management records reserved for external scoring.

\subsubsection{Software Metadata Recovery}

When used individually, logs, telemetry, and SHM achieve TRRs of 91.7\%, 85.3\%, and 94.1\%, respectively. Correlating all three sources increases event-level TRR to 98.5\%, a gain of 4.4 percentage points over SHM, the strongest individual source.

Logs provide explicit operations and timestamps, while telemetry and SHM expose block states and residency transitions. Their complementary information improves coverage of block-associated management activity.

\subsubsection{Hardware Activity Recovery}
\label{subsubsec:hw_recovery}

\begin{table}[t]
  \centering
  \captionsetup{font=normalsize,labelfont=bf,textfont=normalfont,
    justification=centering,singlelinecheck=false,skip=4pt}
  \caption{Hardware side-channel recovery of management-related activity windows (\%).}
  \label{tab:hw_trr}
  \begingroup
  \fontsize{8}{9}\selectfont
  \setlength{\tabcolsep}{2.2pt}
  \setlength{\extrarowheight}{0pt}
  \renewcommand{\arraystretch}{1.0}
  \setlength{\arrayrulewidth}{0.35pt}
  \setlength{\doublerulesep}{1.4pt}
  \arrayrulecolor{black}
  \renewcommand{\tabularxcolumn}[1]{m{#1}}
  \begin{tabularx}{\columnwidth}{l*{3}{>{\centering\arraybackslash}X}}
    \Xhline{0.7pt}
    \rowcolor{white}
    Activity & Precision & Recall & F1 \\
    \hline\hline
    \rowcolor{black!6}
    HIT-related & 88.1 & 81.7 & 84.8 \\
    \rowcolor{white}
    LOAD-related & 96.1 & 92.9 & \textbf{94.5} \\
    \rowcolor{black!6}
    EVICT-related & 91.1 & 87.4 & 89.2 \\
    \Xhline{0.7pt}
  \end{tabularx}
  \endgroup
\end{table}

\begin{table*}[t]
  \centering
  \captionsetup{font=normalsize,labelfont=bf,textfont=normalfont,
    justification=centering,singlelinecheck=false,skip=4pt}
  \caption{Domain-resolved attribute inference results for MAA and SAA (AI-ASR, \%).}
  \label{tab:MAA-SAA}
  \label{tab:MAA}
  \label{tab:SAA}
  \begingroup
  \fontsize{8}{9}\selectfont
  \setlength{\tabcolsep}{2.2pt}
  \setlength{\extrarowheight}{0pt}
  \renewcommand{\arraystretch}{1.0}
  \setlength{\arrayrulewidth}{0.35pt}
  \setlength{\doublerulesep}{1.4pt}
  \setlength{\cmidrulewidth}{0.35pt}
  \setlength{\aboverulesep}{1pt}
  \setlength{\belowrulesep}{1pt}
  \arrayrulecolor{black}
  \renewcommand{\tabularxcolumn}[1]{m{#1}}
  \begin{tabularx}{\textwidth}{cl*{15}{>{\centering\arraybackslash}X}}
    \Xhline{0.7pt}
      & & \multicolumn{5}{c}{\textbf{Quest-Llama}}
      & \multicolumn{5}{c}{\textbf{InfiniGen-Mistral}}
      & \multicolumn{5}{c}{\textbf{RetrievalAttention-Qwen}} \\
    \cmidrule(lr){3-7}\cmidrule(lr){8-12}\cmidrule(lr){13-17}
    \rowcolor{white}
    \multirow{-2}{*}[1.175pt]{\textbf{Attack}}
      & \multirow{-2}{*}[1.175pt]{\textbf{Prompt setting}}
      & Med. & Fin. & Legal & Code & \textbf{Mean}
      & Med. & Fin. & Legal & Code & \textbf{Mean}
      & Med. & Fin. & Legal & Code & \textbf{Mean} \\
    \hline\hline
    \rowcolor{black!6}
     & Templated-Short
      & 94.3 & 99.2 & 95.7 & 91.3 & \textbf{95.1}
      & 92.5 & 98.6 & 94.2 & 88.5 & \textbf{93.5}
      & 96.7 & 99.1 & 96.5 & 92.9 & \textbf{96.3} \\
    \rowcolor{white}
     & Templated-Long
      & 83.4 & 97.7 & 91.8 & 75.4 & \textbf{87.1}
      & 86.7 & 97.8 & 89.5 & 81.1 & \textbf{88.8}
      & 91.1 & 98.2 & 93.8 & 86.6 & \textbf{92.4} \\
    \rowcolor{black!6}
    MAA & Unstructured-Short
      & 87.8 & 92.3 & 86.1 & 88.5 & \textbf{88.7}
      & 86.4 & 91.7 & 84.6 & 81.7 & \textbf{86.1}
      & 90.2 & 92.2 & 86.9 & 90.1 & \textbf{89.9} \\
    \rowcolor{white}
     & Unstructured-Long
      & 78.1 & 85.6 & 81.2 & 72.3 & \textbf{79.3}
      & 81.4 & 85.7 & 78.9 & 68.2 & \textbf{78.6}
      & 85.8 & 86.1 & 73.2 & 83.5 & \textbf{82.2} \\
    \rowcolor{black!6}
     & Cross-Template
      & 72.3 & 78.5 & 80.3 & 75.6 & \textbf{76.7}
      & 67.7 & 71.4 & 73.2 & 76.9 & \textbf{72.3}
      & 82.1 & 73.2 & 66.8 & 63.2 & \textbf{71.3} \\
    \hline
    \rowcolor{white}
     & Templated-Short
      & 88.1 & 92.5 & 89.3 & 85.3 & \textbf{88.8}
      & 86.4 & 92.0 & 88.0 & 82.8 & \textbf{87.3}
      & 90.2 & 92.4 & 90.1 & 86.8 & \textbf{89.9} \\
    \rowcolor{black!6}
     & Templated-Long
      & 75.2 & 87.5 & 82.4 & 68.3 & \textbf{78.4}
      & 78.1 & 87.6 & 80.5 & 73.2 & \textbf{79.9}
      & 81.8 & 88.0 & 84.2 & 78.0 & \textbf{83.0} \\
    \rowcolor{white}
    SAA & Unstructured-Short
      & 80.3 & 84.2 & 78.8 & 80.9 & \textbf{81.1}
      & 79.0 & 83.7 & 77.4 & 74.9 & \textbf{78.8}
      & 82.4 & 84.1 & 79.5 & 82.3 & \textbf{82.1} \\
    \rowcolor{black!6}
     & Unstructured-Long
      & 68.5 & 74.7 & 71.1 & 63.8 & \textbf{69.5}
      & 71.2 & 74.8 & 59.2 & 60.4 & \textbf{66.4}
      & 74.9 & 75.1 & 64.5 & 73.0 & \textbf{71.9} \\
    \rowcolor{white}
     & Cross-Template
      & 62.8 & 67.8 & 69.2 & 65.5 & \textbf{66.3}
      & 59.2 & 62.1 & 63.6 & 66.5 & \textbf{62.9}
      & 70.7 & 63.6 & 58.4 & 55.6 & \textbf{62.1} \\
    \Xhline{0.7pt}
  \end{tabularx}
  \par\vspace{2pt}
  \noindent\parbox{\textwidth}{%
    \fontsize{8}{9}\selectfont\raggedright
    Mean denotes the four-domain mean AI-ASR. MAA uses exported management metadata, whereas SAA uses attacker-side hardware observations.\par}
  \endgroup
\end{table*}

The hardware path is evaluated using operation types and overlapping activity windows rather than logical KV-block identities. Table~\ref{tab:hw_trr} reports F1-scores of 84.8\%, 94.5\%, and 89.2\% for HIT-, LOAD-, and EVICT-related windows, respectively.

LOAD-related windows achieve the highest window-matching F1-score, consistent with the sensitivity of H2D probe latency to transfer contention. HIT-related activity requires combining computation timing with the absence of sustained detected transfers. EVICT-related activity is estimated using the window-level
proxy in Appendix~\ref{app:Eviction-Pressure}. Consecutive reference EVICT events separated by less than $50\,\mathrm{ms}$ are merged into activity windows. The reported 89.2\% F1-score measures one-to-one temporal overlap matching against these windows, following Subsection~\ref{subsec:metrics}. This score evaluates window-level
agreement rather than eviction counts or block identities.

The results establish that both acquisition paths preserve management-related information under their respective observation conditions. We next examine whether this information supports inference of private prompt information.

\subsection{Prompt Privacy Inference}
\label{subsec:attack_perf}

\subsubsection{Prompt Attribute Inference}
\label{subsubsec:AI}

Table~\ref{tab:MAA-SAA} reports domain-specific AI-ASR and four-domain means for MAA and SAA across three system-model configurations and five prompt settings.
For short templated prompts, MAA achieves mean AI-ASRs of 95.1\%, 93.5\%, and 96.3\% on Quest-Llama, InfiniGen-Mistral, and RetrievalAttention-Qwen, respectively, compared with 88.8\%, 87.3\%, and 89.9\% for SAA. Both observation paths thus enable accurate domain inference across the three systems, with MAA benefiting from richer block-associated management information.
Accuracy generally decreases with less structured or longer prompts. On Quest-Llama, MAA drops from 95.1\% for short templated prompts to 88.7\% for short unstructured and 79.3\% for long unstructured prompts. Performance also varies across domains, reaching 99.2\% for financial prompts versus 91.3\% for code prompts under the short templated setting.
Cross-template evaluation further reduces mean AI-ASR to 71.3-76.7\% for MAA and 62.1-66.3\% for SAA. This indicates that management-based inference can generalize beyond the templates used for offline profiling.

\subsubsection{Prompt Semantic Recovery}
\label{subsubsection:sr}

We further evaluate fine-grained recovery of domain, intent, sensitive attribute, and keyword on Quest-Llama. As shown in Table~\ref{tab:semantic-summary}, MSA achieves mean slot accuracies of 95.1\%, 90.1\%, 87.3\%, and 84.4\%, respectively, yielding an overall SR-ASR of 89.2\%. SSA achieves 88.8\%, 83.6\%, 79.7\%, and 76.7\%, with an SR-ASR of 82.2\%. Although metadata provides more detailed block-associated information, anonymous hardware observations also support fine-grained semantic inference. Performance varies across domains and slots; SSA's mean SR-ASR, for example, ranges from 78.4\% on code requests to 86.5\% on financial
requests.

\begin{table}[t]
  \centering
  \captionsetup{font=normalsize,labelfont=bf,textfont=normalfont,
    justification=centering,singlelinecheck=false,skip=4pt}
  \caption{Domain-resolved semantic recovery on Quest-Llama (SR-ASR, \%).}
  \label{tab:semantic-summary}
  \begingroup
  \fontsize{8}{9}\selectfont
  \setlength{\tabcolsep}{2.2pt}
  \setlength{\extrarowheight}{0pt}
  \renewcommand{\arraystretch}{1.0}
  \setlength{\arrayrulewidth}{0.35pt}
  \setlength{\doublerulesep}{1.4pt}
  \arrayrulecolor{black}
  \renewcommand{\tabularxcolumn}[1]{m{#1}}
  \begin{tabularx}{\columnwidth}{ll*{5}{>{\centering\arraybackslash}X}}
    \Xhline{0.7pt}
    Attack & Domain & D & I & A & K & \textbf{SR-ASR} \\
    \hline\hline
    \rowcolor{black!6}
      & Medical & 94.3 & 87.7 & 84.9 & 86.2 & 88.3 \\
    \rowcolor{white}
    MSA & Finance & 99.2 & 95.6 & 92.8 & 85.4 & 93.3 \\
    \rowcolor{black!6}
      & Legal & 95.7 & 90.6 & 87.8 & 84.9 & 89.8 \\
    \rowcolor{white}
      & Code & 91.3 & 86.5 & 83.8 & 81.0 & 85.7 \\
    \hline
    \rowcolor{black!6}
      & Medical & 88.1 & 81.8 & 75.4 & 79.1 & 81.1 \\
    \rowcolor{white}
    SSA & Finance & 92.5 & 89.0 & 85.8 & 78.5 & 86.5 \\
    \rowcolor{black!6}
      & Legal & 89.3 & 83.8 & 80.8 & 77.4 & 82.8 \\
    \rowcolor{white}
      & Code & 85.3 & 79.8 & 76.8 & 71.6 & 78.4 \\
    \Xhline{0.7pt}
  \end{tabularx}
  \par\vspace{2pt}
  \noindent\parbox{\columnwidth}{%
    \fontsize{8}{9}\selectfont\raggedright
    D, I, A, and K denote domain, intent, sensitive attribute, and single
    sensitive-keyword labels. Template-generated
    text is excluded.\par}
  \endgroup
\end{table}




Table~\ref{tab:semantic-examples} illustrates semantic recovery by MSA and SSA on Quest-Llama, with predicted labels presented through fixed templates and incorrect predictions marked. In the financial example, MSA correctly recovers the debt-repayment intent, whereas SSA misidentifies it as investment-return maximization while retaining the financial-distress context. The legal and code examples similarly show that errors in individual semantic slots can coexist with correctly recovered information, highlighting the extent of privacy leakage even under imperfect predictions.

\begin{table*}[t]
  \centering
  \captionsetup{font=normalsize,labelfont=bf,textfont=normalfont,
    justification=centering,singlelinecheck=false,skip=4pt}
  \caption{Illustrative semantic descriptions assembled from predicted labels on Quest-Llama.}
  \label{tab:semantic-examples}
  \begingroup
  \fontsize{8}{9}\selectfont
  \definecolor{SemanticError}{HTML}{B22222}
  \let\SemanticOriginalDagger\dagger
  \renewcommand{\dagger}{\textcolor{SemanticError}{\SemanticOriginalDagger}}
  \setlength{\tabcolsep}{2.2pt}
  \setlength{\extrarowheight}{0pt}
  \renewcommand{\arraystretch}{1.0}
  \setlength{\arrayrulewidth}{0.35pt}
  \setlength{\doublerulesep}{1.4pt}
  \setlength{\aboverulesep}{0pt}
  \setlength{\belowrulesep}{0pt}
  \setlength{\abovetopsep}{0pt}
  \setlength{\belowbottomsep}{0pt}
  \renewcommand{\tabularxcolumn}[1]{m{#1}}
  \begin{tabularx}{\textwidth}{
    >{\centering\arraybackslash}m{0.07\textwidth}
    >{\raggedright\arraybackslash}m{0.12\textwidth}
    >{\raggedright\arraybackslash}X}
    \toprule[0.7pt]
    \rowcolor{white}
    Attack & Target domain
      & \multicolumn{1}{c}{Illustrative reconstructed semantics} \\
    \hline\hline
    \rowcolor{black!6}
      & Medical
      & The inferred request concerns \textbf{medical consultation}. The user seeks \textbf{treatment advice} for a \textbf{chronic condition}, with \textcolor{SemanticError}{\textbf{type 1 diabetes}}$^{\dagger}$ and \textbf{metformin} as sensitive keyword. \\
    \rowcolor{white}
    MSA & Finance
      & The inferred request concerns \textbf{personal finance}. The user wants to \textbf{assess debt-repayment options} under \textbf{financial distress}, with \textbf{bankruptcy} and \textbf{loan default} as sensitive keyword. \\
    \rowcolor{black!6}
      & Legal
      & The inferred request concerns \textbf{legal consultation}. The user seeks to \textbf{review a separation agreement} involving a \textbf{family dispute}, with \textbf{divorce} and \textbf{child custody} as sensitive keyword. \\
    \rowcolor{white}
      & Code
      & The inferred request concerns \textbf{software development}. The user wants to \textbf{generate a security fix} for an \textbf{input-validation vulnerability}, with \textbf{SQL injection} and a \textbf{login endpoint} as sensitive keyword. \\
    \midrule[0.35pt]
    \rowcolor{black!6}
      & Medical
      & The inferred request concerns \textbf{medical consultation}. The user seeks \textbf{treatment advice} for a \textbf{chronic condition}, with \textcolor{SemanticError}{\textbf{type 1 diabetes}}$^{\dagger}$ and \textbf{metformin} as sensitive keyword. \\
    \rowcolor{white}
    SSA & Finance
      & The inferred request concerns \textbf{personal finance}. The user wants to \textcolor{SemanticError}{\textbf{maximize investment returns}}$^{\dagger}$ under \textbf{financial distress}, with \textbf{bankruptcy} and \textbf{loan default} as sensitive keyword. \\
    \rowcolor{black!6}
      & Legal
      & The inferred request concerns \textbf{legal consultation}. The user seeks to \textbf{review a separation agreement} involving an \textcolor{SemanticError}{\textbf{employment dispute}}$^{\dagger}$, with \textbf{divorce} and \textbf{child custody} as sensitive keyword. \\
    \rowcolor{white}
      & Code
      & The inferred request concerns \textbf{software development}. The user wants to \textbf{generate a security fix} for an \textbf{input-validation vulnerability}, with \textcolor{SemanticError}{\textbf{buffer overflow}}$^{\dagger}$ and a \textbf{login endpoint} as sensitive keyword. \\
    \bottomrule[0.7pt]
  \end{tabularx}
  \par\vspace{2pt}
  \noindent\parbox{\textwidth}{%
    \fontsize{8}{9}\selectfont\raggedright
    Bold phrases reproduce the emphasized information in the original examples;
    a red dagger ($^{\dagger}$) marks an incorrect prediction. Plain text includes
    template-generated connective wording and is excluded from scoring. These
    examples illustrate semantic-label inference, not verbatim prompt
    reconstruction. Keyword labels may contain multiple words; each complete label
    is treated as a single prediction target.\par}
  \endgroup
\end{table*}

\begin{figure*}[t]
\centering
\includegraphics[width=\textwidth]{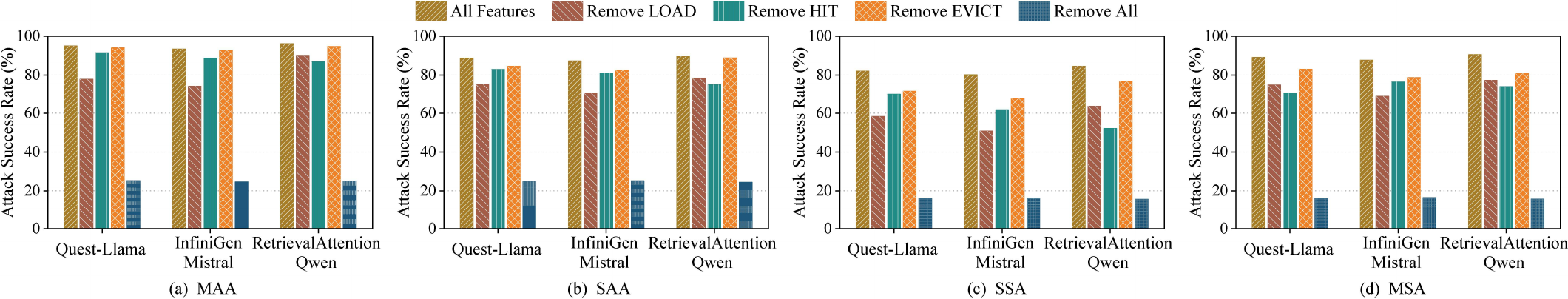}
\caption{\textbf{Contribution of management-related features.}
Attack accuracy for MAA, SAA, SSA, and MSA across the three system-model configurations using the full feature representation, after removing HIT-, LOAD-, or EVICT-associated features, and after removing all three groups. Each ablated model is retrained.}
\label{fig:ablation_components}
\end{figure*}

\subsubsection{End-to-End Attack Evaluation}
\label{subsubsec:end_to_end}

The reported ASR is measured using the full online acquisition-to-prediction pipeline, with metrics defined in Subsection~\ref{subsec:metrics}. Hardware observations are limited to a $5.12$\,s horizon from the estimated activity onset and may cover only part of decoding.

\noindent\textbf{Additional Quest-only results.}
As a supplementary check under Quest-Llama, we construct, within each source dataset, a binary intent-classification task by selecting two intent labels from that dataset's label space, and train and test a separate classifier on that dataset. The reported positive-class accuracies are 93.8\%, 98.6\%, 95.1\%, and 90.3\% for the medical, financial, legal, and code datasets, respectively. Because each classifier is trained and tested within a single dataset, these results hold source corpus, formatting, and domain fixed. The observed separability therefore cannot be attributed to differences across datasets.


\subsection{Sources of Privacy Leakage}
\label{subsec:ablation}

We examine the contributions of CPU-GPU transfer activity and individual KV-management event features to privacy inference.


\noindent\textbf{Contribution of Transfer Observations}. We compare three hardware feature configurations on Quest-Llama using 16-token blocks, a 20\% GPU-residency budget, and 1,000 short templated test prompts. The configurations are TLB-only (page-probe kernel responses), H2D-only (transfer-latency and activity-batch features), and their fusion. H2D-only achieves an AI-ASR of 85.2\%, substantially exceeding TLB-only (64.5\%), while fusion further improves accuracy to 88.8\%. These results establish CPU-GPU transfer activity as a strong leakage signal, with page-probe kernel responses providing complementary information.


\noindent\textbf{Contribution of Management-Event Features}. We further evaluate the contribution of HIT-, LOAD-, and EVICT-associated features by removing each group and retraining all four attack variants across three system-model configurations using short templated prompts.
Figure~\ref{fig:ablation_components} shows that the full feature representation generally achieves the highest accuracy. Removing LOAD or HIT causes larger performance declines than removing EVICT, although their relative contributions vary across systems and tasks. On Quest-Llama, LOAD removal affects MAA more strongly, whereas HIT removal has a greater impact on MSA. The smaller effect of EVICT removal suggests a supplementary role for replacement-related features.

Removing all three feature groups reduces AI-ASR to approximately 25\% and SR-ASR to approximately 16\%. The resulting performance drops indicate that these features contribute substantially to domain inference and structured semantic recovery.

\subsection{Sensitivity and Robustness}
\label{subsec:robustness}

\subsubsection{Impact of KV-Cache Configurations}
\label{sec:ablation_kv}

We examine the sensitivity of MAA to GPU-residency budget, logical KV-block size, and context length across all three system-model configurations.
\begin{table}[t]
  \centering
  \captionsetup{font=normalsize,labelfont=bf,textfont=normalfont,
    justification=centering,singlelinecheck=false,skip=4pt}
  \caption{Sensitivity of MAA to KV-cache configurations (AI-ASR, \%).}
  \label{tab:kv-config-sensitivity}
  \begingroup
  \fontsize{8}{9}\selectfont
  \setlength{\tabcolsep}{2.2pt}
  \setlength{\extrarowheight}{0pt}
  \renewcommand{\arraystretch}{1.0}
  \setlength{\arrayrulewidth}{0.35pt}
  \setlength{\doublerulesep}{1.4pt}
  \arrayrulecolor{black}
  \renewcommand{\tabularxcolumn}[1]{m{#1}}
  \begin{tabularx}{\columnwidth}{
    l
    >{\centering\arraybackslash}m{0.17\columnwidth}
    *{3}{>{\centering\arraybackslash}X}}
    \Xhline{0.7pt}
    \rowcolor{white}
    Factor & Setting & Quest & InfiniGen & Retrieval \\
    \hline\hline
    \rowcolor{black!6}
      & 20\% & 95.1 & 93.5 & 96.3 \\
    \rowcolor{white}
    Residency budget & 40\% & 92.4 & 90.8 & 93.7 \\
    \rowcolor{black!6}
      & 60\% & 89.5 & 87.9 & 91.2 \\
    \hline
    \rowcolor{white}
      & 8 tokens & 96.2 & 94.6 & 97.1 \\
    \rowcolor{black!6}
    Block size & 16 tokens & 95.1 & 93.5 & 96.3 \\
    \rowcolor{white}
      & 32 tokens & 93.1 & 91.4 & 94.8 \\
    \hline
    \rowcolor{black!6}
      & 1K & 95.1 & 93.5 & 96.3 \\
    \rowcolor{white}
    Context length & 2K & 91.8 & 91.5 & 94.6 \\
    \rowcolor{black!6}
      & 3K & 87.1 & 88.8 & 92.4 \\
    \rowcolor{white}
      & 4K & 78.6 & 81.2 & 86.5 \\
    \Xhline{0.7pt}
  \end{tabularx}
  \par\vspace{2pt}
  \noindent\parbox{\columnwidth}{%
    \fontsize{8}{9}\selectfont\raggedright
    Quest, InfiniGen, and Retrieval denote their respective system-model
    configurations. Each factor is varied within the evaluated setup.\par}
  \endgroup
\end{table}
\begin{figure*}[t]
\centering
\includegraphics[width=0.95\textwidth]{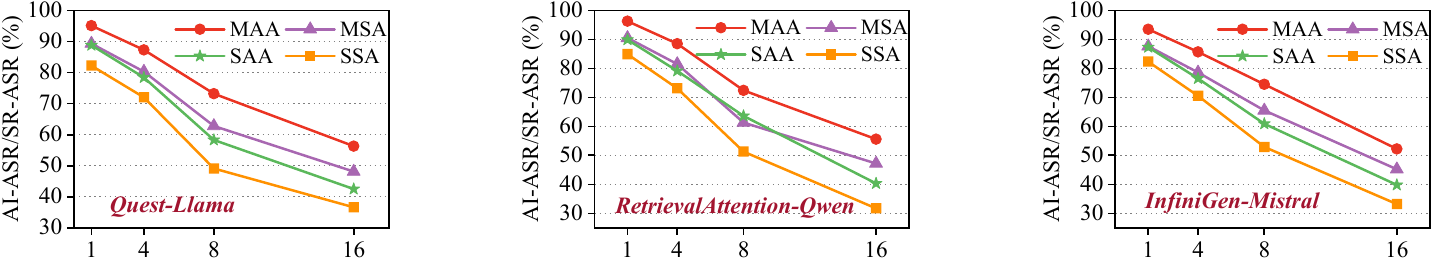}
\caption{\textbf{Attack performance under concurrent workloads.}
AI-ASR and SR-ASR of the four attacks on Quest-Llama, InfiniGen-Mistral, and RetrievalAttention-Qwen with 1, 4, 8, and 16 asynchronous workloads. Hardware localization failures are counted as unsuccessful attacks.}
\label{fig:concurrency}
\end{figure*}
\begin{figure*}[t]
    \centering
    \includegraphics[width=0.95\textwidth]{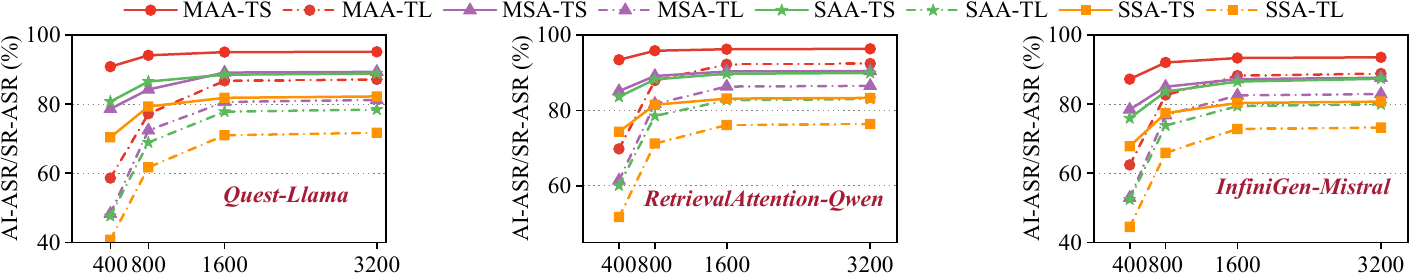}
    \caption{\textbf{Impact of offline profiling data scale
    on attack performance.} AI-ASR for MAA and SAA and SR-ASR for MSA and SSA across the three system-model configurations. TS and TL denote short and long templated prompts, respectively; training sizes range from 400 to 3,200 samples per domain.}
    \label{fig:ablation_data}
\end{figure*}
Table~\ref{tab:kv-config-sensitivity} reveals three trends. First, increasing GPU residency from 20\% to 60\% reduces MAA accuracy across all systems (95.1\% to 89.5\% on Quest-Llama), consistent with fewer nonresident accesses and transfers. Second, larger logical blocks reduce access granularity: Quest-Llama accuracy decreases from 96.2\% with 8-token blocks to 93.1\% with
32-token blocks. The selected-token budget is held fixed when varying block size.
Third, increasing context length from 1K to 4K tokens reduces Quest-Llama accuracy from 95.1\% to 78.6\%. Longer contexts change the volume and composition of management activity, potentially diluting domain-related features.

\subsubsection{Robustness under Concurrent Workloads}

Concurrent requests can affect both the victim's cache-residency history and the attacker's shared-resource measurements. We therefore evaluate MAA, SAA, MSA, and SSA with 1, 4, 8, and 16 asynchronous workloads across all three systems.

Figure~\ref{fig:concurrency} shows declining accuracy as concurrent workload count increases. At four workloads, MAA and SAA achieve 87.3\% and 78.4\% AI-ASR on Quest-Llama, compared with 88.5\% and 79.1\% on RetrievalAttention-Qwen. At 16 workloads, Quest-Llama MAA and SAA decline to 56.3\% and 42.5\%, while MSA and SSA reach 48.1\% and 36.6\% SR-ASR.
The interfering requests arrive asynchronously rather than in synchronized batches. Concurrent execution can alter cache residency, increase shared-resource contention, and complicate target-request localization. The substantial accuracy decline therefore highlights the importance of
evaluating the complete acquisition pipeline. 


\subsection{Offline Profiling Cost and Data Requirements}
\label{subsec:cost}

\begin{table}[t]
  \centering
  \captionsetup{font=normalsize,labelfont=bf,textfont=normalfont,
    justification=centering,singlelinecheck=false,skip=4pt}
  \caption{Offline observation collection time.}
  \label{tab:cost}
  \begingroup
  \fontsize{8}{9}\selectfont
  \setlength{\tabcolsep}{2.2pt}
  \setlength{\extrarowheight}{0pt}
  \renewcommand{\arraystretch}{1.0}
  \setlength{\arrayrulewidth}{0.35pt}
  \setlength{\doublerulesep}{1.4pt}
  \setlength{\cmidrulewidth}{0.35pt}
  \setlength{\aboverulesep}{1pt}
  \setlength{\belowrulesep}{1pt}
  \arrayrulecolor{black}
  \renewcommand{\tabularxcolumn}[1]{m{#1}}
  \begin{tabularx}{\columnwidth}{l*{4}{>{\centering\arraybackslash}X}}
    \Xhline{0.7pt}
    \multirow{2}{*}{System}
      & \multicolumn{2}{c}{Metadata}
      & \multicolumn{2}{c}{Hardware} \\
    \cmidrule(lr){2-3}\cmidrule(lr){4-5}
      & s/prompt & Total (h) & s/prompt & Total (h) \\
    \hline\hline
    \rowcolor{black!6}
    Quest & 2.21 & 7.4 & 3.43 & 11.5 \\
    \rowcolor{white}
    InfiniGen & 1.95 & 6.5 & 3.15 & 10.5 \\
    \rowcolor{black!6}
    RetrievalAttention & 2.45 & 8.2 & 3.64 & 12.2 \\
    \Xhline{0.7pt}
  \end{tabularx}
  \endgroup
\end{table}

Table~\ref{tab:cost} summarizes observation collection across the three system-model configurations, using 12,000 auxiliary prompts per configuration (3,000 per domain). Metadata and hardware acquisition take 1.95--2.45\,s and 3.15--3.64\,s per prompt, totaling 6.5--8.2 and 10.5--12.2 hours, respectively. Hardware acquisition is slower because it requires concurrent probing and signal processing. These times exclude deployment preparation, calibration, and model training.

\subsubsection{Impact of Profiling Data Scale}
\label{sec:ablation_data}

We vary the auxiliary training size from 400 to 3,200 samples per domain for all four attacks, using short and long templated prompts with source-disjoint test records. The training data are drawn from an expanded auxiliary pool with no source-record overlap with the fixed test set. Figure~\ref{fig:ablation_data} shows that attack accuracy generally improves with auxiliary data size, with the largest gains occurring between 400 and approximately 1,600 samples per domain. Improvements diminish toward 3,200 samples. Long templated prompts generally require more profiling data than short prompts while retaining lower accuracy, and semantic recovery tends to require more data than domain inference.

\section{Mitigation Strategies and Trade-offs}
\label{sec:defense}

The preceding evaluation demonstrates privacy leakage through KV-cache management. We investigate two mitigation strategies targeting different aspects of observable KV-loading behavior: fixed-budget loading obfuscation masks variations in transfer counts and ordering, while dynamic timing perturbation disrupts temporal patterns. We evaluate their effectiveness against metadata-based prompt inference and the associated inference latency overhead.

\subsection{Fixed-Budget Loading Obfuscation}

Fixed-budget loading obfuscation weakens the correspondence between query-dependent KV demands and observable transfer patterns by padding transfer counts and randomizing loading order.

At each eligible KV-loading operation $t$, let $n_t$ denote the number of required KV pages and $K_{\mathrm{load}}$ the configured page budget. When $n_t\leq K_{\mathrm{load}}$, the system transfers $K_{\mathrm{load}}-n_t$ additional padding pages and randomly permutes their order with the required pages. Padding pages undergo actual CPU-to-GPU transfers but are excluded from attention computation, preserving the attention inputs.

The defense applies to operations that load KV states from CPU to GPU: per-step loading during decoding for Quest and InfiniGen, and layerwise loading during prefill for RetrievalAttention, whose decoding uses CPU-side retrieval and partial attention. For operations within the budget, padding equalizes transfer counts while randomization obscures their ordering. Operations exceeding the budget do not benefit from the fixed-count guarantee. We use $K_{\mathrm{load}}=65$ pages in our evaluation. Under the evaluated configurations, the per-step required pages typically range from 13 to 52 (for 1K-4K contexts at a 20\% budget), which remains below $Kload=65$. The defense therefore covers the vast majority of loading operations. To ensure that obfuscation operates without changing the observer's view, padding pages are assigned valid logical block identifiers and are recorded in the exported metadata indistinguishably from required loads. The budget is enforced at the 16-token logical-block granularity used by the observation layer.

\subsection{Dynamic Timing Perturbation}
\label{subsec:dynamic_timing}

Dynamic timing perturbation weakens the temporal regularity of KV-loading activity by inserting an input-independent delay before each eligible loading operation $t$:
\begin{equation}
    \delta_t\sim\mathcal{U}(0,T_{\max}),
    \qquad T_{\max}=5\,\mathrm{ms},
    \label{eq:defense-timing}
\end{equation}
where $\mathcal{U}$ denotes the uniform distribution.

The randomized delays alter the timing and relative alignment of loading events without deliberately changing the transferred KV states or their counts. This disrupts temporal management patterns while leaving other observable information largely unaffected. The additional delays also increase inference latency.

\subsection{Defense Effectiveness and Overhead}
\label{subsec:defense_eval}

\noindent\textbf{Evaluation setup.}
We evaluate both defenses across the three system-model configurations using short templated prompts, measuring MAA accuracy and inference latency under defended and undefended conditions.
We consider two attacker settings. In the \emph{defense-aware} setting, the attacker trains and tests on observations collected under the same defense. In the \emph{defense-oblivious} setting, the attacker trains on undefended observations and tests directly on defended observations. Both settings use disjoint training and test prompts, following the data split in the main evaluation.

\begin{table}[t]
    \centering
    \caption{MAA domain-inference accuracy under KV-loading defenses (AI-ASR, \%).}
    \label{tab:defense_accuracy}
    \begingroup
    \footnotesize
    \setlength{\tabcolsep}{2pt}
    \renewcommand{\arraystretch}{1.12}
    \setlength{\arrayrulewidth}{0.35pt}
    \setlength{\doublerulesep}{1.4pt}
    \setlength{\aboverulesep}{0pt}
    \setlength{\belowrulesep}{0pt}
    \arrayrulecolor{black}
    \renewcommand{\tabularxcolumn}[1]{m{#1}}
    \begin{tabularx}{\columnwidth}{
        l*{5}{>{\centering\arraybackslash}X}
    }
        \toprule
        & \multirow{2}{*}{\shortstack{No\\defense}}
        & \multicolumn{2}{c}{Fixed-budget}
        & \multicolumn{2}{c}{Timing perturbation}\\
        \cmidrule(lr){3-4}\cmidrule(l){5-6}
        System & & Aware & Obliv. & Aware & Obliv.\\
        \hline\hline
        \rowcolor{black!6}
        Quest
        & 95.1 & 73.2 & 55.3 & 81.5 & 69.1\\
        \rowcolor{white}
        InfiniGen
        & 93.5 & 71.8 & 52.8 & 80.1 & 66.5\\
        \rowcolor{black!6}
        RetrievalAttn.
        & 96.3 & 74.5 & 50.9 & 82.8 & 72.1\\
        \bottomrule
    \end{tabularx}
    \par\smallskip
    {\footnotesize\raggedright
    Aware: trained and tested under the same defense.
    Obliv.: trained without defense and tested with defense.
    All results use MAA.
    \par}
    \endgroup
\end{table}

\noindent\textbf{Attack accuracy.}
Table~\ref{tab:defense_accuracy} shows that both defenses reduce MAA accuracy across all three systems. Under defense-aware profiling, fixed-budget obfuscation reduces AI-ASR by 21.7-21.9 percentage points to 71.8-74.5\%, whereas timing perturbation yields reductions of 13.4-13.6 points to 80.1-82.8\%.
Without defense-specific retraining, accuracy decreases further to 50.9-55.3\% under fixed-budget obfuscation and 66.5-72.1\% under timing perturbation, reflecting the distribution shift between training and test observations. Fixed-budget obfuscation provides stronger leakage reduction in both settings, consistent with its modification of transfer counts and ordering rather than timing alone. Nevertheless, substantial inference capability remains under defense-aware profiling.

\begin{figure}[t]
    \centering
    \includegraphics[width=0.75\columnwidth]{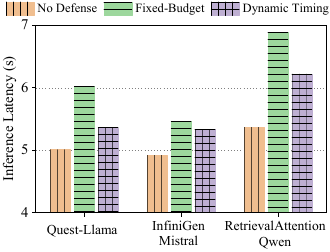}
    \caption{\textbf{Inference latency under KV-loading defenses.}
    Latency across the three system-model configurations without defense and under the two mitigation strategies.}
    \label{fig:defense-latency}
\end{figure}

\noindent\textbf{Inference latency.}
Figure~\ref{fig:defense-latency} shows that both defenses increase inference latency. On Quest-Llama, fixed-budget obfuscation incurs approximately 20\% overhead, compared with 7.2\% for timing perturbation. The former introduces additional CPU-GPU transfers, whereas the latter delays existing loading operations.

In summary, these results reveal a leakage-latency trade-off: stronger suppression of observable loading patterns comes with greater inference overhead, while adaptive profiling can still exploit residual management information.

\section{Conclusion}
\label{sec:conclusion}

This work reveals a privacy risk beyond cached KV contents: query-driven CPU-GPU KV-cache management leaves input-dependent footprints that can expose private prompt information. Through KvTrail, we demonstrate how exported management metadata and anonymous shared-GPU observations can be exploited without accessing prompt text or KV tensor contents. Our evaluation establishes domain-level leakage across three KV-selection systems and structured semantic recovery on Quest-Llama. Notably, CPU-GPU transfer contention alone supports accurate domain inference, identifying data movement itself as a significant leakage signal.
Our defense evaluation reveals a privacy-performance trade-off: obfuscating KV-loading behavior reduces metadata-based leakage but increases inference latency, while substantial leakage persists under defense-aware profiling. These findings underscore the need to protect cache-management behavior alongside cached KV data. Future work will investigate less controlled deployment conditions, open-world inputs, and stronger defenses.



\bibliographystyle{IEEEtran}
\bibliography{reference}

\appendices

\section{Comparison with Related Work}
\label{app:related-work-comparison}

Table~\ref{tab:related-work-comparison} compares representative privacy-leakage attacks in LLM inference by their leakage signals, adversarial observation conditions, and inference targets. We distinguish KvTrail's metadata and hardware paths to reflect their different observation capabilities.

\begin{table*}[t]
    \centering
    \caption{Comparison of privacy-leakage surfaces in LLM inference.}
    \label{tab:related-work-comparison}

    \begingroup
    \small
    \setlength{\tabcolsep}{4pt}
    \renewcommand{\arraystretch}{1.20}

    \begin{tabularx}{\textwidth}{
        >{\raggedright\arraybackslash}p{0.16\textwidth}
        >{\raggedright\arraybackslash}p{0.24\textwidth}
        >{\raggedright\arraybackslash}p{0.29\textwidth}
        >{\raggedright\arraybackslash}X
    }
    \toprule
    \textbf{Work}
    & \textbf{Leakage Signal}
    & \textbf{Adversarial Observation}
    & \textbf{Inference Target} \\
    \midrule

    PROMPTPEEK~\cite{Wu25NDSS}
    & Serving-order changes under prefix caching
    & Queries to a shared-prefix service
    & Other users' prompts \\

    \rowcolor{black!6}
    Shadow in the Cache~\cite{Luo26NDSS}
    & KV tensor contents
    & KV-cache and model-weight access
    & User input text \\

    Gao et al.~\cite{Gao25USENIX}
    & CPU embedding-cache activity and decoding timing
    & Local execution with shared model pages
    & Input and output text \\

    \rowcolor{black!6}
    MoEcho~\cite{Ding25CCS}
    & MoE expert-activation footprints
    & CPU cache or GPU counter/TLB probing
    & Prompt attributes and response tokens \\

    SparLeak~\cite{Chen26SparLeak}
    & Sparse-attention GPU memory-access patterns
    & Shared GPU, public template, and probe calibration
    & Query attributes and generated tokens \\

    \midrule

    \rowcolor{black!6}
    \textbf{KvTrail (Metadata)}
    & Exported KV-management records
    & Compromised metadata consumer
    & Prompt domains and semantic slots \\

    \textbf{KvTrail (Hardware)}
    & Transfer contention and anonymous GPU activity
    & Co-resident GPU process
    & Prompt domains and semantic slots \\

    \bottomrule
    \end{tabularx}
    \endgroup

    \par\smallskip
    {\footnotesize\raggedright
    KvTrail's metadata path uses instrumented management exports,
    whereas its hardware path relies on calibrated probes,
    known request timing, and controlled cache initialization.
    \par}
\end{table*}

\section{Statistical Evidence of Prompt-Dependent KV Access}
\label{app:preliminary-evidence}

We examine KV access patterns on Quest-Llama with KV-cache offloading enabled. We consider two comparisons: medical versus financial prompts, and lung cancer versus gastric cancer prompts within the medical domain. Prompt length and template structure are controlled within each comparison. Both figures use a zero-based global logical-block index $g=(\ell-1)M+(m-1)$. Here, $\ell$ and $m$ denote the one-based layer and within-layer block indices, respectively, and $M$ is the number of blocks per layer. The plotted index ranges span multiple layers. For each KV block, we compute a two-sample $t$-statistic from the observed access statistics. We use $|t|>4.5$ to identify prominent differences between the groups.

\begin{figure}[!t]
    \centering

    \begin{minipage}[t]{0.48\linewidth}
        \centering
        \subfloat[Medical vs. Financial]{%
            \includegraphics[width=\linewidth]{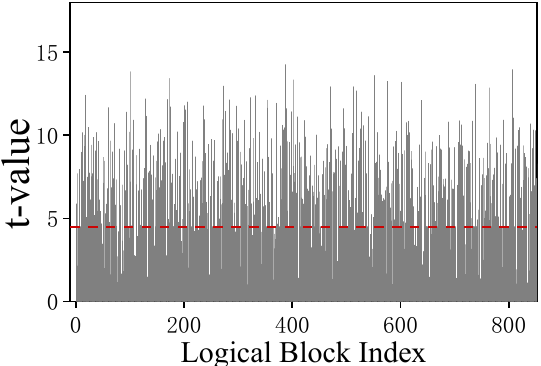}
            \label{fig:ttest-a}%
        }
    \end{minipage}\hfill%
    \begin{minipage}[t]{0.48\linewidth}
        \centering
        \subfloat[Lung Cancer vs. Gastric Cancer]{%
            \includegraphics[width=\linewidth]{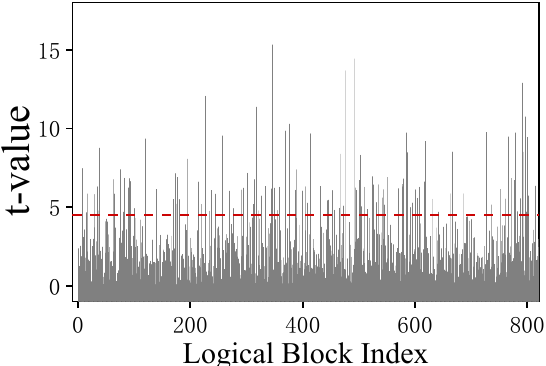}
            \label{fig:ttest-b}%
        }
    \end{minipage}

    \caption{\textbf{Block-level $t$-statistics across prompt groups.}
    The dashed red line marks the threshold $|t|=4.5$.
    Blocks exceeding this threshold exhibit pronounced
    differences in access statistics between the groups.}
    \label{fig:ttests}
\end{figure}

As shown in Figure~\ref{fig:ttests}, 72.89\% of KV blocks exceed this threshold for medical versus financial prompts, compared with 14.74\% for lung cancer versus gastric cancer prompts. These results indicate differences in access patterns both across domains and between semantic groups within the same domain. A larger fraction of blocks exceeds the threshold in the cross-domain comparison.

\begin{figure}[t]
    \centering
    \includegraphics[width=0.9\linewidth]{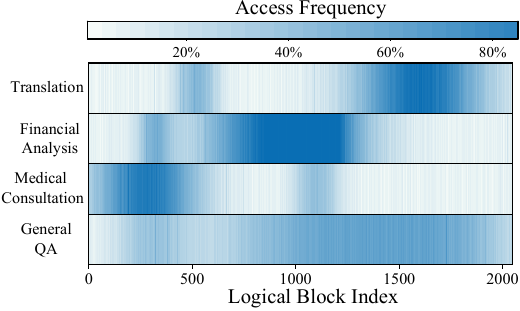}
    \caption{\textbf{Normalized KV-block access frequencies across task categories.}
    Different tasks exhibit distinct concentrations of
    accesses across logical KV blocks.}
    \label{fig:heatmap}
\end{figure}

Figure~\ref{fig:heatmap} provides complementary evidence through normalized block-access frequencies across four task categories. The different concentrations of KV accesses further illustrate the input dependence of cache-access behavior, providing empirical motivation for KvTrail's management-based privacy inference.

\section{Metadata Trace Acquisition Details}
\label{app:metadata-details}

\subsection{Exported Records and Observation Granularity}

In our experiments, instrumentation exports management logs, telemetry, and shared-memory (SHM) records to the compromised consumer. These records constitute the designated metadata view available to the evaluated observer. These sources differ in the information they provide and in their temporal granularity.

Management logs contain explicit records of available HIT, LOAD, and EVICT events, together with their associated request identifiers, execution steps, layer indices, logical block identifiers, and timestamps. Telemetry and SHM provide snapshots of block residency or other management states. The consumer accesses only the fields included in the designated export; it does not read inference-worker private memory or evaluator-only reference logs.

For a fixed request and layer, KvTrail compares consecutive residency snapshots using Eq.~\eqref{eq:metadata-differencing}. The resulting block additions and removals indicate net residency transitions within the corresponding sampling interval.

HIT activity is obtained from explicit operation records or available access counters because repeated reuse does not necessarily change GPU residency.

\subsection{Cross-Source Alignment}

KvTrail correlates available records using request associations, layer indices, logical block identifiers, and temporal information.

Explicit operation records retain their recorded timestamps and ordering. Residency transitions inferred from snapshots remain associated with the sampling intervals in which they occurred. Records referring to the same logical block are linked to combine access information with residency-state observations.

The resulting request-level metadata observation contains the available block-associated operations and state changes. It does not assume that periodic snapshots reveal every event or that all record sources have identical temporal resolution.

\section{Hardware Trace Acquisition Details}
\label{app:hardware-probe-config}

\subsection{Probe Configuration and Calibration}

The H2D probe measures $1$\,KB copies at $1$\,ms intervals using CUDA Events. The computation probe
times $256\times256$ FP16 matrix multiplications in a separate CUDA stream. Page probing uses $64$ preallocated $2$\,MB pages following a fixed auxiliary-buffer preparation sequence~\cite{jin2026NDSS}. Each probe invocation scans all $64$ pages in one kernel, and the kernel's total completion latency is recorded as one sample.

The reference H2D latency is the median of three baseline repetitions without victim inference or with KV offloading disabled. The evaluated detector uses a $200\,\mu\mathrm{s}$ absolute-latency threshold and requires three consecutive above-threshold samples. Computation and page-probe thresholds target at most 5\% empirical false positives on disjoint auxiliary calibration data.
All thresholds are fixed before testing.

For target localization, the known submission time anchors the first sustained transfer-activity segment. A return to baseline followed by a $20$\,ms idle interval provides the candidate ending. Ambiguous or unsuccessful localization attempts remain failures in the final end-to-end evaluation. Reference records are excluded from online processing.

\subsection{Page-Probe Response Encoding}

Let $T_{j,r}^{\mathrm{probe}}$ denote the total completion latency of probe kernel invocation $r$ assigned to statistical window $W_j$. Each invocation scans all $64$ probe pages and contributes one latency sample. The index $r$ identifies a measured invocation, not an individual
probe page or a victim KV block. KvTrail applies the calibrated threshold $T_{\mathrm{probe,th}}$
to obtain
\begin{equation}
    u_{j,r}
    =
    \begin{cases}
      1, & T_{j,r}^{\mathrm{probe}}
           <T_{\mathrm{probe,th}},\\
      0, & T_{j,r}^{\mathrm{probe}}
           \geq T_{\mathrm{probe,th}}.
    \end{cases}
    \label{eq:tlb-response}
\end{equation}

The encoded invocation latencies form the window-associated vector $\mathbf{u}_j=(u_{j,1},\ldots,u_{j,n_j})$, where $n_j$ is the number of measured probe kernel invocations
assigned to $W_j$.

The index $r$ identifies one kernel invocation that scans all $64$ probe pages and produces a single latency sample. The resulting vector is used only as an anonymous activity observation.

\subsection{Eviction-Pressure Window Assignment}
\label{app:Eviction-Pressure}
The cumulative replacement-pressure proxy $\widehat{P}(\tau)$ is defined in Eq.~\eqref{eq:eviction-pressure} using the cumulative detected-batch count $N_{\mathrm{batch}}(\tau)$, where $\tau$ denotes continuous observation time. Its empirical threshold $\theta$ is expressed in detected-batch units, with its numerical value set equal to $C_{\mathrm{slot}}$ in the evaluated implementation.

For statistical window $W_j=(a_j,b_j]$, where $a_j$ and $b_j$ are observation times, KvTrail computes the increment of the cumulative replacement-pressure proxy:
\begin{equation}
    \widetilde{e}_j
    =
    \widehat{P}(b_j)-\widehat{P}(a_j).
    \label{eq:proxy-window-increment}
\end{equation}

The quantity $\widetilde{e}_j$ is the increment of the replacement-pressure proxy within $W_j$, expressed in detected-batch units. It serves as a window-level replacement-pressure feature and does not count evicted KV blocks. 

\subsection{Temporal Alignment}

KvTrail partitions the estimated observation interval into consecutive $10$\,ms statistical windows. Candidate transfer and computation segments are assigned to their corresponding windows according to their detected onset. Page-probe responses are aligned with the same temporal reference, while replacement-pressure estimates contribute window-level features.

The resulting observations retain transfer intensity, activity timing, anonymous page responses, and derived replacement-pressure information. 


\section{Trace Encoding and Model Configuration}
\label{app:inference-config}

\subsection{Channel-Specific Features}

KvTrail applies the channel-specific representation function $\Phi_c$ defined in Eq.~\eqref{eq:feature-representation}.

For the metadata channel, the representation includes the available block-access distributions, HIT/LOAD/EVICT activity, residency transitions, and event timing. Spatial information is derived from the block identifiers present in the exported view.

For the hardware channel, the representation includes H2D latency statistics, above-threshold sample counts, candidate transfer-batch counts and durations, inter-batch gaps, computation-activity indicators, page-response statistics, and the replacement-pressure proxy.

Additional temporal information includes the relative window index and offset from the estimated request onset. The implemented hardware representation contains approximately $32$ features per statistical window.


\subsection{Fixed-Length Encoding}

KvTrail organizes each observation into a sequence of $10$\,ms statistical windows. The maximum number of retained windows is $J_{\max}=512$, corresponding to an observation horizon of $5.12$\,s.

Shorter sequences are padded to $J_{\max}$ windows with an associated mask, while longer sequences are truncated to the first $J_{\max}$ windows. The resulting sequence is flattened into a fixed-dimensional classifier input.

The retained representation describes only the observed activity within this horizon and need not cover the complete decoding phase.


\subsection{Model Training}

KvTrail uses Random Forest classifiers with $100$ estimators and a maximum tree depth of $10$. The evaluated train/test split is $75\%/25\%$, with disjoint prompt records.

Attribute inference uses four domain classes: medical, financial, legal, and code.

Semantic recovery uses a separately trained domain classifier $f_{\mathrm D}^{(c)}$, distinct from $f_{\mathrm A}^{(c)}$ used for attribute inference. KvTrail first predicts the domain and then invokes domain-specific classifiers for intent, sensitive attributes, and keywords:

For domain $d\in\mathcal{Y}$, its semantic training subset is
\begin{equation}
    \mathcal{D}_{\mathrm{S},d}^{(c)}
    =
    \bigl\{
       (\Phi_c(o_c^{(j)}),
         i(p_j),a(p_j),\kappa(p_j)):
       d(p_j)=d
    \bigr\}.
\label{eq:domain-specific-training}
\end{equation}

Each domain contains three intent classes, $60$ sensitive-attribute classes, and $60$ single-label keyword classes.

During online inference, KvTrail first predicts the domain and selects the corresponding downstream classifiers using that prediction, as defined in Eq.~\eqref{eq:online-semantic}. The true domain is not supplied to the downstream prediction procedure.

\section{Ethical and Generative AI Usage Considerations}
KvTrail investigates privacy leakage from query-driven KV-cache management. We use four publicly available datasets (MedQuAD, FinQA, CUAD, and CodeXGLUE) and controlled experiments. In Software Metadata, experimental instrumentation exports designated management records to a modeled compromised metadata consumer. In Hardware Sidechannel, a co-resident process uses only its own H2D, computation-probe, and page-probe measurements. Neither path accesses victim prompts, responses, or KV tensor contents. The resulting HIT, LOAD, and EVICT patterns can reveal prompt domains, intents, sensitive attributes, and keywords, potentially exposing users' interests, circumstances, and intentions and enabling unauthorized profiling. Although publication may lower the barrier to misuse, we believe that exposing this leakage and evaluating defenses provide important benefits for improving LLM-serving privacy. We evaluate fixed-budget loading obfuscation and dynamic timing perturbation; both reduce MAA accuracy under the tested configurations, at the cost of additional latency. We did not identify or exploit an unauthorized-access vulnerability in a specific third-party production deployment, or access or disrupt third-party production systems. We plan to notify the maintainers of the evaluated KV-selection implementations and coordinate before releasing implementation-specific exploitation details.

We evaluate Quest with Llama-2-7B, InfiniGen with Mistral-7B, and RetrievalAttention with Qwen2.5-7B-Instruct, selected to cover different KV-selection mechanisms at comparable model scales. The models are used for inference evaluation, not fine-tuning; dataset splits, prompt counts, context lengths, hardware, and profiling costs are reported in Sections 5.1 and 5.6. ChatGPT was used only for title brainstorming and editorial language refinement. It was not used for prompt generation, attack implementation, trace processing, annotation, model training, data analysis, or result generation. The authors independently verified the experiments, analyses, claims, figures, and references and take responsibility for the manuscript.

\end{document}